\documentclass[aps,prd,twocolumn,floatfix,amsmath,amssymb,longbibliography]{revtex4-2}

\usepackage[utf8]{inputenc}
\usepackage{graphicx}
\usepackage{bm}
\usepackage{multirow}
\usepackage{placeins}
\usepackage{xcolor}
\usepackage[colorlinks=true,linkcolor=blue,citecolor=blue,urlcolor=blue]{hyperref}

\DeclareMathOperator\BR{BR}
\newcommand{\MET}{\vec p_{T}^{\,\rm miss}}

\begin{document}

\title{Reconstruction of $b$-Hadron Semileptonic Decays:\\ Analytical Approximation vs.\ Machine Learning}

\author{Yevgeny Kats}
\email{katsye@bgu.ac.il}

\author{Rubin Naim}
\email{naimrubi@post.bgu.ac.il}

\author{David Uzan}
\email{daviduz@post.bgu.ac.il}
\affiliation{Department of Physics, Ben-Gurion University, Beer-Sheva 8410501, Israel}

\begin{abstract}
At hadron colliders, the neutrino in semileptonic $b$-hadron decays escapes detection, and the visible decay products together with the $b$-hadron flight direction can determine the neutrino momentum only up to a twofold ambiguity. The reconstruction becomes even harder in the presence of additional neutral decay products, which cannot be separated from neutral fragmentation products, or when the decay vertex position cannot be determined sufficiently precisely. We study this reconstruction for inclusive $\Lambda_b\to X_c\mu^-\bar\nu_\mu$ decays inside $b$ jets under ATLAS/CMS-like conditions. Using a parameterized detector model, we compare an analytical approximation with a fully connected neural network and a transformer. The reconstruction is assessed through the test case of $b$-quark polarization and spin-correlation measurements, which use the neutrino momentum in the $\Lambda_b$ rest frame. Even without detector effects, the analytical approximation considerably increases the number of events required, most strongly for the polarization along the jet axis, and the vertex resolution increases it much further. The networks recover a large part of this loss, with the transformer performing best along the jet axis. With a vertex resolution based on projections for the High-Luminosity LHC, they need only a few times as many events as an ideal reconstruction to reach a given precision on the polarization. For spin correlations, the networks improve on the analytical approximation by up to an order of magnitude.
\end{abstract}

\maketitle

\section{Introduction}
\label{sec:intro}

Semileptonic decays account for roughly a quarter of all $b$-hadron decays and underlie a large part of flavor physics. They give access to the CKM matrix elements $|V_{cb}|$ and $|V_{ub}|$ and to the hadronic form factors of the $b\to c$ and $b\to u$ transitions~\cite{Dingfelder:2016twb,Gambino:2020jvv}. They are also used to measure $b$-hadron lifetimes, mixing and CP violation in mixing, and to tag the flavor of $b$ hadrons~\cite{Banerjee:2024znd}. Ratios of their rates for different lepton flavors, in particular for $\tau$ leptons relative to electrons and muons, test lepton-flavor universality~\cite{Bernlochner:2021vlv,Banerjee:2024znd}. However, the decaying hadron cannot be reconstructed directly because the neutrino in the final state escapes detection. The simplest approach to account for the neutrino scales the momentum of the visible decay products by a correction factor taken from simulation. It was used in the measurements of the $B^0_s$ lifetime and oscillation frequency with semileptonic decays at the Tevatron~\cite{CDF:1998Bs,CDF:2006dms,D0:2006dms} and at LHCb~\cite{LHCb:2013dms}. Its resolution is limited by the spread of the correction factor. A related rest-frame approximation, in which the hadron is assigned the longitudinal boost of its visible decay products, underlies the LHCb tests of lepton-flavor universality with muonic $\tau$ decays~\cite{LHCb:2015RDstar}. Machine-learned corrections to the energies of $b$ jets account on average for the neutrinos of semileptonic decays inside the jets~\cite{CMS:2019bjetreg}, but the decays themselves are not reconstructed.

A more precise approach exploits the topology of the decay. It was introduced for charm semileptonic decays in fixed-target experiments~\cite{E653:1993,E791:1998,FOCUS:2004} and proposed for $b$ hadrons at hadron colliders in Ref.~\cite{Dambach:2006ha}. The flight direction of the hadron is given by the line from the primary vertex (PV) to the secondary vertex (SV) at which it decays. Combined with the visible decay products and with four-momentum conservation for the known hadron mass, it fixes the neutrino momentum transverse to the flight direction and determines the longitudinal component up to a twofold ambiguity. This topological reconstruction improves the proper-time resolution for $B^0_s$ oscillations~\cite{Dambach:2006ha} and for the $B^0$ lifetime~\cite{Dambach:2009wda}. The ambiguity can be resolved when the hadron originates from a narrow excited state, such as $\Sigma_b^{(*)}\to\Lambda_b\pi$ or $B^{*0}_{s2}\to B^-K^+$, whose decay kinematics provide an additional constraint~\cite{Stone:2014,LHCb:2018Bs2}. At LHCb, the topological reconstruction underlies the first determination of $|V_{ub}|$ with a baryonic decay, $\Lambda_b\to p\mu^-\bar\nu_\mu$~\cite{LHCb:2015eia}, and the measurement of the ratio $|V_{ub}|/|V_{cb}|$ with $B^0_s\to K^-\mu^+\nu_\mu$ decays~\cite{LHCb:2020ist}. It is also used in the measurements of the differential decay rates of $\Lambda_b\to\Lambda_c^+\mu^-\bar\nu_\mu$~\cite{LHCb:2017IW} and $B^0_s\to D_s^{*-}\mu^+\nu_\mu$~\cite{LHCb:2020DsStarShape}, and of the decays $B^0\to D^{*-}\tau^+\nu_\tau$ and $\Lambda_b\to\Lambda_c^+\tau^-\bar\nu_\tau$ with three-prong $\tau$ decays~\cite{LHCb:2017tau3prong,LHCb:2022RLc}. The proposed angular analyses of $B\to D^*\mu\nu$ decays rely on it as well~\cite{Dedu:2023yxx,Dedu:2023thesis}. These analyses use either the corrected mass~\cite{LHCb:2015eia} or the momentum transfer $q^2$, computed from the parent-hadron mass, the momenta of the visible decay products and the flight direction. They handle the ambiguity by selecting on both solutions, by unfolding, or by choosing the solution closer to an estimate of the hadron momentum obtained from the flight distance~\cite{Ciezarek:2016lqu}. The $|V_{cb}|$ measurement with $B^0_s\to D_s^{(*)-}\mu^+\nu_\mu$ decays avoids the solutions altogether by fitting the visible momentum transverse to the flight direction~\cite{LHCb:2020Vcb}. In the analyses that use the solutions, the resolution of the neutrino and $b$-hadron momenta is limited by the ambiguity and by the vertex resolution, and roughly 20\% of the candidates have no real solution~\cite{LHCb:2020Vcb,Ge:2022xrv}. Neural networks have also been used to choose between the two solutions, either by identifying the correct one directly or by estimating the hadron momentum from the flight vector, improving the $q^2$ resolution by up to about 40\% relative to a random choice~\cite{Ge:2022xrv,Wang:2022wujns}.

In this paper we study the reconstruction of semileptonic $b$-hadron decays in a setting that has received little attention, namely $\Lambda_b$ baryons produced inside $b$ jets at ATLAS or CMS. We consider the inclusive decays $\Lambda_b\to X_c\mu^-\bar\nu_\mu$, where $X_c$ denotes any set of particles containing a charmed hadron. Since $\Lambda_b$ baryons retain a large part of the polarization of the $b$ quarks from which they originate, these decays can be used to measure the polarization and spin correlations of $b$ quarks in high-$p_T$ processes such as $t\bar t$ and $b\bar b$ production~\cite{Galanti:2015pqa,Kats:2023zxb}. At the High-Luminosity LHC (HL-LHC), the general-purpose detectors~\cite{ATLAS:2008xda,CMS:2008xjf} are each expected to record about 3000~fb$^{-1}$~\cite{Apollinari:2015wtw}, compared with about 300~fb$^{-1}$ planned for LHCb after its second upgrade~\cite{LHCb:2018roe}. ATLAS and CMS therefore give access to samples of high-$p_T$ $b$ hadrons that are much larger than those available at LHCb, at the cost of a coarser vertex resolution and without the hadron identification provided there by the ring-imaging Cherenkov (RICH) detectors~\cite{LHCbRICH:2012mgd}.

The reconstruction task we address here is more challenging than in the cases studied so far. The $\Lambda_b$ is embedded in a jet, so that its decay products have to be separated from the fragmentation products. Charged particles can be assigned through their tracks to the PV (where the fragmentation occurs) or to the SV, but neutral particles cannot. Neutral decay products are therefore indistinguishable from the neutral fragmentation products, and the visible system remains incomplete. They are present here because we do not restrict the decay to $\Lambda_b\to\Lambda_c^+\mu^-\bar\nu_\mu$. To retain the large event samples that the applications require, we accept any additional particles (typically pions) produced together with the $\Lambda_c^+$. An analytical approximation proposed in Ref.~\cite{Galanti:2015pqa} adapts the method of Ref.~\cite{Dambach:2006ha} to this more complicated case. We study its performance using a parameterized model of the tracking, calorimeter and vertex resolutions, and then present a more powerful approach based on machine learning.

We quantify the reconstruction quality in the application mentioned above: the measurement of the polarization and spin correlations of $b$ quarks, which was the original motivation for the analytical approximation of Ref.~\cite{Galanti:2015pqa}. Heavy-quark symmetry implies that a $\Lambda_b$ baryon largely retains the polarization of the $b$ quark from which it was produced~\cite{Mannel:1991bs,Falk:1993rf}, with a partial loss through $\Sigma_b^{(\ast)}\to\Lambda_b\pi$ decays. This loss is parameterized by retention factors for the longitudinal and transverse polarization with respect to the fragmentation axis, $r_L$ and $r_T$, which are expected to lie in the ranges $0.4\lesssim r_L\lesssim0.8$ and $0.5\lesssim r_T\lesssim0.8$~\cite{Falk:1993rf,Galanti:2015pqa}. These factors are a simple proxy for the polarized fragmentation functions~\cite{Chen:1994ar,deFlorian:1997zj,Metz:2016swz} and are of interest in their own right. Once they are measured in a sample of $b$ quarks of known polarization, such as the nearly fully left-handed $b$ quarks from top-quark decays, the $\Lambda_b$ becomes a polarimeter for $b$ quarks in any other sample~\cite{Galanti:2015pqa}. The spin correlations of $b\bar b$ pairs from QCD production, which are predicted to be sizable~\cite{Kats:2023zxb}, are a prime target. These have recently been proposed as a setting for tests of quantum entanglement with quarks lighter than the top quark~\cite{Afik:2025grr}, in analogy with the top-quark measurements of ATLAS and CMS~\cite{ATLAS:2019zrq,CMS:2019nrx,ATLAS:2023fsd,CMS:2024pts,CMS:2024zkc} and the corresponding predictions~\cite{Mahlon:2010gw,Bernreuther:2015yna}. The $\Lambda_b$ polarization has been measured at LEP in $Z\to b\bar b$ decays using semileptonic $\Lambda_b$ decays, although with large statistical uncertainties~\cite{ALEPH:1995aqx,OPAL:1998wmk,DELPHI:1999hkl}. At the LHC, it has been measured in inclusive QCD production using the rare but fully reconstructible $\Lambda_b\to J/\psi(\to\mu^+\mu^-)\Lambda(\to p\pi^-)$ decays by LHCb~\cite{LHCb:2013hzx,LHCb:2020iux}, ATLAS~\cite{ATLAS:2014swk}, and CMS~\cite{CMS:2018wjk}, and found consistent with zero, as expected for that production mechanism. Neither the polarization of $b$ quarks from top-quark decays nor the spin correlations of $b\bar b$ pairs in QCD production have been measured.

The polarization is extracted from the angular distribution of a decay product in the $\Lambda_b$ rest frame, and the semileptonic channel is the natural choice, as proposed in Ref.~\cite{Galanti:2015pqa}, for two reasons. First, the neutrino~\footnote{Throughout the paper, ``the neutrino'' denotes the $\bar\nu_\mu$ from the $\Lambda_b$ decay or the $\nu_\mu$ from the $\bar\Lambda_b$ decay. The $\bar\Lambda_b$ decays are analyzed in the same way, with a spin-analyzing power of opposite sign.} in these decays is an ideal spin analyzer, with a spin-analyzing power $\kappa_\nu\simeq1$~\cite{Manohar:1993qn,Galanti:2015pqa}. Second, semileptonic decays are abundant. With a branching ratio of about 11\% for $\Lambda_b\to\Lambda_c^+\mu^-\bar\nu_\mu+{\rm anything}$~\cite{ParticleDataGroup:2026aaa}, they yield samples orders of magnitude larger than fully reconstructible decays such as $\Lambda_b\to J/\psi\Lambda$. High-statistics samples are essential for measuring the polarization of $b$ quarks from top-quark decays, and even more so for $b$ quarks from processes beyond the Standard Model. They are also needed for the spin correlations of $b\bar b$ pairs, which require both quarks to hadronize into $\Lambda_b$ baryons and both baryons to decay to the chosen final state. Decays with an electron instead of the muon can contribute to the statistics, but the identification of electrons inside jets is more difficult, and we therefore do not consider these decays here.

This application is a demanding test of the reconstruction. The observable is the direction of the neutrino momentum in the $\Lambda_b$ rest frame, so the reconstruction must provide the full neutrino momentum and the $\Lambda_b$ momentum that defines the rest frame, rather than a single kinematic variable such as $q^2$. In addition, the twofold ambiguity in the solution for the neutrino momentum component along the flight direction directly affects the measurement of the longitudinal polarization. Reference~\cite{Galanti:2015pqa} projected the sensitivity to the polarization of $b$ quarks in $t\bar t$ events, and Ref.~\cite{Kats:2023zxb} the sensitivities to the polarization and spin correlations of $b$ quarks in $b\bar b$ events. Both found these measurements to be within reach of the LHC datasets, assuming that the analytical approximation reconstructs the decay with adequate accuracy. This assumption has not been examined so far, and it is tested here for the $b\bar b$ events of Ref.~\cite{Kats:2023zxb}.

The paper is organized as follows. Section~\ref{sec:observables} defines the observables and the conventions. The event simulation is described in Sec.~\ref{sec:pythia}. The analytical reconstruction and its performance are presented in Sec.~\ref{sec:analytical}, and the neural-network reconstruction, including the input features, the architectures, the training and the results, in Sec.~\ref{sec:ml}. Section~\ref{sec:sensitivity} updates the sensitivity projections of Ref.~\cite{Kats:2023zxb}. We conclude in Sec.~\ref{sec:conclusions}. Appendix~\ref{app:BR-corrections} describes the branching-ratio corrections applied in the simulation, Appendix~\ref{app:detector} the emulation of the detector resolution, Appendix~\ref{app:stats} the statistical figure of merit, Appendix~\ref{app:n-axis} the effect of the vertex position uncertainty on the decay angles with respect to the different axes, and Appendix~\ref{app:networks} the architectures, loss functions and training parameters of the networks.

\section{Observables and conventions}
\label{sec:observables}

We use the helicity basis $\{\hat k,\hat n,\hat r\}$ customary in top-quark polarization and spin-correlation measurements~\cite{Bernreuther:2015yna,ATLAS:2016bac,CMS:2019nrx}.
The $\hat k$ axis is defined by the direction of the $b$ jet containing the $\Lambda_b$ in the center-of-mass (CM) frame of the two $b$ jets, which approximates the $b\bar b$ CM frame. The $\hat n$ and $\hat r$ axes are constructed from $\hat k$ and the beam axis $\hat p$, which is parallel to the $z$ axis of the detector frame:
\begin{equation}
\hat r = \frac{\hat p - \hat k\cos\Theta}{\sin\Theta},~~~\hat n = \hat r\times \hat k, ~~~
\text{with } \cos\Theta=\hat k\cdot\hat p,
\label{eq:axis_def}
\end{equation}
all computed in the CM frame of the two $b$ jets.

The angle $\alpha_i$ between the axis $i$ and the neutrino momentum, evaluated in the $\Lambda_b$ rest frame reached by a boost from the CM frame of the two $b$ jets, is distributed as
\begin{equation}
\frac1\sigma \frac{d\sigma}{d\cos\alpha_i} = \frac12\left(1+P_i\cos\alpha_i\right).
\label{eq:angularDistEq}
\end{equation}
For a $\Lambda_b\bar\Lambda_b$ pair, the distribution of the same-axis product $X_{ii}=\cos\alpha_i^1\cos\alpha_i^2$ (with the indices 1 and 2 denoting the $\Lambda_b$ and the $\bar\Lambda_b$) is
\begin{equation}
\frac1\sigma\frac{d\sigma}{dX_{ii}} = \frac12\left(1-C_{ii}X_{ii}\right)\log{(|X_{ii}|^{-1})},
\label{eq:sameAxisDist}
\end{equation}
and for two different axes $i\neq j$, the quantities $X^\pm_{ij}=\cos\alpha_i^1\cos\alpha_j^2\pm\cos\alpha_j^1\cos\alpha_i^2$ are distributed as
\begin{equation}
\frac1\sigma\frac{d\sigma}{dX_{ij}^\pm} = \frac12\left(1-\frac{C_{ij}\pm C_{ji}}{2}X^\pm_{ij}\right)\arccos{(|X^\pm_{ij}|)}.
\label{eq:diffAxisDist}
\end{equation}

The angular distribution coefficients $P_i$ and $C_{ij}$ are related to the polarization $b_i$ and the spin-correlation parameters $c_{ij(\ell)}$ of the $b$ quarks by
\begin{equation}
\begin{gathered}
P^\pm_i=\kappa_\pm\,r_i\,f\, b^\pm_i,\qquad
C_{ii}=\kappa_+\kappa_-\,r_i^2\,f\,c_{ii},\qquad \\C_{ij}^\pm = 2\kappa_+\kappa_-\,r_ir_j\,f\,c_{ij(\ell)},
\end{gathered}
\label{eq:P,C}
\end{equation}
where $C_{ij}^\pm \equiv C_{ij}\pm C_{ji}$ and the elements of the $b\bar b$ spin-correlation matrix $\tilde C$ are encoded in $c_{ij}=(\tilde C_{ij}+ \tilde C_{ji})/2$ and $c_{\ell}=\frac12\epsilon_{ij\ell}\tilde C_{ij}$. The superscripts $+$ and $-$ of $P_i$ and $b_i$ refer to the $\Lambda_b$ (and the $b$ quark) and to the $\bar\Lambda_b$ (and the $\bar b$ quark).
We denote by $\kappa_\pm$ the spin-analyzing powers of the $\Lambda_b$ and $\bar\Lambda_b$ decays, by $r_i$ the retention factor along the axis $i$ ($r_L$ for $\hat k$ and $r_T$ for $\hat r$ and $\hat n$), and by $f$ the purity of the sample.
These idealized expressions assume that the background events have the same angular distributions as unpolarized and uncorrelated $\Lambda_b$ decays, i.e.\ those of Eqs.~\eqref{eq:angularDistEq}--\eqref{eq:diffAxisDist} with $P_i=C_{ij}=0$, so that they only dilute the coefficients by the factor $f$. A background with different distributions would contribute to the measured distributions with weight $1-f$ and would have to be modeled and subtracted. In this work, background processes are not simulated and enter only through $f$. The retention factors depend in principle on the energy fraction $z=E_{\Lambda_b}/E_b$ through the polarized fragmentation functions. We treat them as constants, since the $b$-quark fragmentation function is peaked in $z$~\cite{Adamov:2000is,ALEPH:2001pfo,DELPHI:2011aa,OPAL:2002plk,SLD:2002poq,*SLD:2002poq_erratum} and the data required to resolve the full polarized fragmentation functions are not yet available.

\section{Event simulation}
\label{sec:pythia}

\subsection{Event generation and selection}
\label{sub:pythia-dijet}

We generate $pp\to b\bar b$ events at $\sqrt{s}=14$~TeV with Pythia~8.315~\cite{Sjostrand:2014zea,Bierlich:2022pfr}, using the default tune and parton distribution functions and a generator-level cut of $\hat p_T>28$~GeV on the hard process, which enhances the number of events in the kinematic range of interest. Decays are simulated within $\sqrt{x^2+y^2}<1000$~mm transversely and $|z|<3000$~mm longitudinally, roughly matching the dimensions of the ATLAS and CMS tracking volumes. To increase the number of signal events, $\Lambda_b$ baryons are forced to decay semileptonically with a muon~\footnote{While this is fully justified for the spin-correlation measurement sample, it is not so for the polarization measurement sample, where only one $\Lambda_b$ needs to decay semileptonically. The resulting effect on the other $b$ jet is discussed below, together with that of the modified $\Lambda_c^+$ decays.}. The simulated decay channels and the corrections applied to the Pythia branching ratios are described in Appendix~\ref{app:BR-corrections}.

Jets are clustered with the anti-$k_t$ algorithm~\cite{Cacciari:2008gp}
with $R=0.5$, as implemented in FastJet~\cite{Cacciari}. The inputs are
all final-state particles with $|\eta|<2.4$ other than neutrinos, where
charged particles are required to have $p_T>0.5$~GeV. This is done twice, once on the generator-level particles, for the results without detector effects, and once on the smeared tracks and calorimeter objects of Appendix~\ref{app:detector}, for the results with detector effects.

The two $b$ jets are identified by ghost association, which replaces the $b$ tagging of an experiment. The two highest-$p_T$ $b$ hadrons of the event, each taken as the last $b$ hadron of its decay chain, are included in the clustering with their energies and momenta scaled down by a large factor, so that they do not affect the jets. Events are considered signal events for the polarization measurement if at least one of these $b$ hadrons is a $\Lambda_b$. The jet that contains it is referred to as the $\Lambda_b$ jet, and the jet that contains the other $b$ hadron as the partner $b$ jet.

We adopt the \emph{exclusive} selection of Refs.~\cite{Galanti:2015pqa,Kats:2023zxb}, in which a fully reconstructed $\Lambda_c^+$ is required in the decay in addition to the muon. While this reduces the event yield, it increases the sample purity by eliminating most of the background from semileptonic $b$-meson decays. The exclusive selection also allows the reconstruction of the tertiary vertex (TV), at which the $\Lambda_c^+$ decays, and guarantees that the SV position is always defined, since the muon track and the $\Lambda_c^+$ trajectory originate from it. The displacement vectors $\vec V_{\rm SV-PV}$, from the PV to the SV, and $\vec V_{\rm TV-SV}$, from the SV to the TV, are used below. Only $\Lambda_c^+$ decays in which all final-state particles are charged are used, with a total branching ratio of about 18\%~\cite{Kats:2023zxb}. They are listed in Table~\ref{tab:decay_scheme}. To implement this selection, the simulation is modified such that only these $\Lambda_c^+$ decay channels are allowed~\footnote{The modification also affects $\Lambda_c^+$ baryons that do not originate from a $\Lambda_b$, mainly those produced in $B$-meson decays in the other jet. The $B^0$ and $B^+$ mesons account for about 80\% of the $b$ hadrons. Of these, $B^0$ mesons produce a $\Lambda_c^+$ or $\bar\Lambda_c^-$ in 5.0--8.1\% of their decays, and $B^+$ mesons in 4.9\%~\cite{ParticleDataGroup:2026aaa}. Therefore, in the worst case, about 5\% of the events are affected. A comparable fraction of events, given by the fragmentation fraction $f(b\to\Lambda_b) \sim 4\%$ in Pythia, contains a $\Lambda_b$ in the other jet, which is forced to decay semileptonically.
In both cases, only the constituents of the other jet change. They enter the reconstruction solely through the CM-frame estimate and the missing transverse momentum. The latter is affected mainly by the additional neutrino from the semileptonic $\Lambda_b$ decay. Given the small fractions of these events, the resulting inaccuracy of our simulation is small.}.

\begin{table}[tbp]
\caption{Decay modes of the $\Lambda_c^+$ used in the exclusive selection and their branching ratios~\cite{ParticleDataGroup:2026aaa}. For the two-stage decays, both the branching ratio of the first stage and the total branching ratio, which includes the subsequent $\Lambda$ and $K_S$ decays, are given.}
\label{tab:decay_scheme}
\begin{ruledtabular}
\begin{tabular}{lcc}
Decay mode & First-stage BR & Total BR \\\hline
$\Lambda_c^+\to p K^- \pi^+$ & & 6.3\% \\
$\Lambda_c^+\to\Lambda\pi^+ \to p \pi^- \pi^+$ & 1.3\% & 0.8\% \\
$\Lambda_c^+\to pK_S\to p \pi^- \pi^+$ & 1.6\% & 1.1\% \\
$\Lambda_c^+\to \Lambda \pi^+\pi^+\pi^-\to p\pi^+\pi^+\pi^-\pi^-$ & 3.6\% &2.3\% \\
$\Lambda_c^+\to p K_S \pi^+ \pi^- \to p \pi^+ \pi^+ \pi^- \pi^-$ & 1.6\% &1.1\% \\
$\Lambda_c^+\to \Sigma^+ \pi^+ \pi^-$ & & 4.5\% \\
$\Lambda_c^+\to \Sigma^- \pi^+ \pi^+$ & & 1.9\% \\
\hline
Total & & 18\% \\
\end{tabular}
\end{ruledtabular}
\end{table}

The $\Sigma^\pm$ baryons produced in two of the decays are required to have a transverse decay length above 13~cm. They can then be reconstructed as pixel tracklets, i.e.\ tracks built from pixel-detector hits only, as in ATLAS searches for disappearing tracks~\cite{ATL-PHYS-PUB-2019-011,ATLAS:2017oal,ATLAS:2022rme,ATLAS:2026hnb}. For the two-stage decays, we require the $\Lambda$ or $K_S$ to decay to the charged final states listed in Table~\ref{tab:decay_scheme}, which are reconstructed in ATLAS with large-radius tracking (LRT)~\cite{ATL-PHYS-PUB-2017-014,ATL-PHYS-PUB-2019-013,ATLAS:2023nze}. The reconstruction efficiencies of the various $\Lambda_c^+$ decay modes are not modeled, although they would change their relative weights.

The missing transverse momentum, $\MET$, denoted MET below, is used both to choose between the two solutions of the analytical reconstruction and as an input to the neural networks. It is computed as the negative vector sum of the transverse momenta of the visible particles. Muons with $p_T>0.5$~GeV and $|\eta|<2.7$, the pseudorapidity coverage of the ATLAS muon spectrometer~\cite{ATLAS:2016lqx}, and the other charged particles with $p_T>0.5$~GeV and $|\eta|<2.4$ enter through their measured momenta. Neutral particles, as well as charged particles other than muons outside the tracker acceptance but within $|\eta|<4.9$, enter through their calorimeter energies, once without and once with detector effects (Appendix~\ref{sub:tracking}),
\begin{equation}
p_x = E\frac{\cos\phi}{\cosh\eta},\qquad p_y = E\frac{\sin\phi}{\cosh\eta}.
\end{equation}

For the polarization analysis, the $\Lambda_b$ jet is required to have $p_T^{\rm jet}>40$~GeV, a requirement that roughly represents the single-muon trigger, which is not simulated.
The triggers and the expected event yields are discussed in Ref.~\cite{Kats:2023zxb}. Such values of $p_T^{\rm jet}$ are also typical of other samples of $b$ jets in ATLAS and CMS, e.g.\ those from top-quark decays.
For the spin-correlation analysis, the two $b$ hadrons must be a $\Lambda_b$ and a $\bar\Lambda_b$, with $p_T^{\rm jet}>40$~GeV for the leading and $p_T^{\rm jet}>20$~GeV for the subleading jet. In both analyses, the two $b$ jets must lie within $|\eta|<2.4$, and the muon from the $\Lambda_b$ decay must satisfy $|\eta|<2.4$ and $p_T>0.5$~GeV. All requirements are applied to the quantities obtained after the detector smearing of Appendix~\ref{app:detector}.

\subsection{Polarization and spin-correlation reweighting}
\label{sub:reweighting}

Standard event generators do not propagate the quark polarization through the parton shower and hadronization, so the simulated $\Lambda_b$ decays are unpolarized. Polarized and spin-correlated samples are obtained by reweighting. Each event is assigned a weight equal to the ratio of the polarized to the unpolarized distribution of Sec.~\ref{sec:observables}, evaluated at the truth-level decay angles.

For the polarization we use the benchmark values $P_i=\{-0.5,0,0.5\}$, which correspond to a fully polarized $b$ quark, $r_{L/T}\sim0.5$, and no background. Since QCD $b\bar b$ production yields unpolarized quarks at leading order, these values serve as a sensitivity benchmark rather than as an expectation for the dijet sample. For the same-axis correlations we use $C_{ii}=\{-0.25,0,0.25\}$, since the relation to the quark spin correlations involves $r^2_{L/T}$. For the different-axis combinations we use $C_{ij}\pm C_{ji}=\{-0.5,0,0.5\}$, which corresponds to the same benchmark range for the individual coefficients.

\section{Analytical reconstruction}
\label{sec:analytical}

\subsection{Method}
\label{sub:analytical-method}

For the reconstruction of the $X_c\mu$ system and the neutrino we follow Ref.~\cite{Galanti:2015pqa}, in which measurable quantities are used to approximate the kinematics of the $\Lambda_b$ decay products. In contrast to earlier applications of this type of reconstruction~\cite{Dambach:2006ha,Dambach:2009wda}, the decay chains considered here contain neutral hadrons, mainly $\pi^0$ mesons. This complicates the reconstruction, since such particles are also produced in the fragmentation and cannot be distinguished experimentally from those of the decay.

The energy of the $X_c\mu$ system is estimated from the corrected jet energy $E'_{\rm jet}$, which is obtained by subtracting from the jet energy the energies of all tracks that originate from the PV, computed from the track momenta under the pion-mass hypothesis. The energy $E_{\rm neutral,frag}$ of the neutral particles produced in fragmentation has to be subtracted as well,
\begin{equation}
E_{X_c\mu} =E'_{\rm jet}-E_{\rm neutral, frag}.
\label{eq:E_x_mu}
\end{equation}
We estimate $E_{\rm neutral,frag}$ by using the fact that the average energy fraction $\langle z\rangle$ carried by a $b$ hadron relative to the parent $b$ quark is about 70\%~\cite{ALEPH:2001pfo,DELPHI:2011aa,OPAL:2002plk,SLD:2002poq,*SLD:2002poq_erratum,ATLAS:2022miz,ATLAS:2021agf,CMS-PAS-TOP-18-012},
\begin{equation}
E_{\Lambda_b} \approx \langle z \rangle E_b,
\label{eq:E_lam_q}
\end{equation}
and assuming that the particles produced alongside the $\Lambda_b$, which carry an energy $(1-\langle z\rangle)E_b$ on average, are mostly pions, one third of which are neutral:
\begin{equation}
E_{\rm neutral, frag} \simeq \frac{1-\langle z \rangle}{3}E_b.
\label{eq:E_neutral q}
\end{equation}
Combining Eqs.~\eqref{eq:E_x_mu}--\eqref{eq:E_neutral q} with $E_{\Lambda_b}=E_{X_c\mu}+E_\nu$ expresses the $X_c\mu$ energy in terms of the corrected jet energy and the (unknown) neutrino energy:
\begin{align}
E_{X_c\mu} &=\frac{3\langle z \rangle E'_{\rm jet}-\left(1-\langle z \rangle\right)E_\nu}{1+2\langle z \rangle} \simeq \frac{3\langle z \rangle }{1+2\langle z \rangle}E'_{\rm jet}. \label{eq:Exmu}
\end{align}
The second term in the numerator is dropped in the approximation on the right-hand side, since it is typically an order of magnitude smaller than the first. Refining the result iteratively with the resulting estimate of $E_\nu$ yields a negligible improvement.

The direction of the $X_c$ momentum is approximated by the direction of the total momentum of the tracks in the jet that do not originate from the PV, excluding the muon. This is exact only when all particles accompanying the $\Lambda_c^+$ leave tracks, and is otherwise a rough estimate. The magnitude of $\vec p_{X_c}$ is obtained from $E_{X_c}=E_{X_c\mu}-E_\mu$ and an assumed mass, $m_{X_c}\approx m_{\Lambda_c^+}$ in general and $m_{X_c}=2.6$~GeV for events with exactly two tracks from the SV in addition to the muon, motivated by $m_{\Lambda_c^+}+2m_{\pi^\pm}\approx 2.6~$GeV.
When the estimated $E_{X_c}$ is smaller than the assumed mass, the approximation breaks down and we set $\vec p_{X_c}=0$.

Given the reconstructed $X_c\mu$ system, the neutrino momentum follows from four-momentum conservation in the $\Lambda_b$ decay, with the $\Lambda_b$ flight direction estimated by $\vec V_{\rm SV-PV}$. Decomposing the $X_c\mu$ momentum into its components perpendicular ($\vec P_\perp$) and parallel ($\vec P_\parallel$) to the flight direction, and denoting the invariant mass and the energy of the $X_c\mu$ system by $m_{X_c\mu}$ and $E_{X_c\mu}$, one obtains~\cite{Dambach:2006ha}
\begin{equation}
\vec{P}_\nu^\perp = -\vec{P}_\perp,~~\vec{P}_\nu^\parallel=-\vec{a}\pm\sqrt{b}\,\vec{e}_\parallel,
\label{eq:neutrino_momentum}
\end{equation}
where $\vec e_\parallel$ is the unit vector along $\vec V_{\rm SV-PV}$ and
\begin{equation}
\begin{gathered}
\vec{a} = \frac{\left(m_{\Lambda_b}^2-m_{X_c\mu}^2-2P^2_\perp\right) \vec{P}_\parallel}{2\left(P_\parallel^2-E_{X_c\mu}^2\right)},\\
b = \frac{\left( m_{\Lambda_b}^2-m_{X_c\mu}^2-2P^2_\perp\right)^2 E_{X_c\mu}^2}{4\left(P_\parallel^2-E_{X_c\mu}^2\right)^2}+\frac{E_{X_c\mu}^2P_\perp^2}{P_\parallel^2-E_{X_c\mu}^2}.
\end{gathered}
\label{eq:nu_solutions}
\end{equation}
Since the $\Lambda_b$ momentum has no component perpendicular to its flight direction, the perpendicular component of the neutrino momentum is fixed to $-\vec P_\perp$, whereas the parallel component is determined only up to the twofold ambiguity of Eq.~\eqref{eq:neutrino_momentum}.

The parallel component becomes complex when $b<0$. This does not occur with truth-level inputs, but it arises from the approximations above and from the detector resolution. Without detector effects, this happens in 19.8\% of the events, and with detector effects this fraction rises to 48.5\%. These events can either be assigned $b=0$, which dilutes the angular distributions, or discarded altogether.
We instead keep the $b<0$ events, with $b$ set to zero, in a separate histogram and treat the two subsets as two channels of the same measurement, as described in Appendix~\ref{app:stats}. For the spin correlations, we split the events into four subsets, according to whether $b<0$ or $b>0$ for each of the $\Lambda_b$ and the $\bar\Lambda_b$. The gain of the multi-channel treatment relative to setting $b=0$ is marginal in the absence of detector effects but substantial once the vertex position uncertainty is included. The largest gain is on the $\hat k$ axis.

For $b>0$ the two solutions remain, of which only one is correct. The MET provides a criterion to choose between them. We compute the transverse distance between the MET vector and the transverse component of each solution, and select the solution closer to it. Among the events with $b>0$, this selects the correct solution in 84.9\% of the events without detector effects and in 83.5\% with the detector effects.

Combining the four-momenta of the reconstructed $X_c\mu$ system and of the neutrino gives the reconstructed $\Lambda_b$.

\subsection{Results}

\begin{figure*}[t]
\centering
\includegraphics[trim={0.40cm 0.12cm 0.92cm 1.35cm},clip,width=0.319\textwidth]{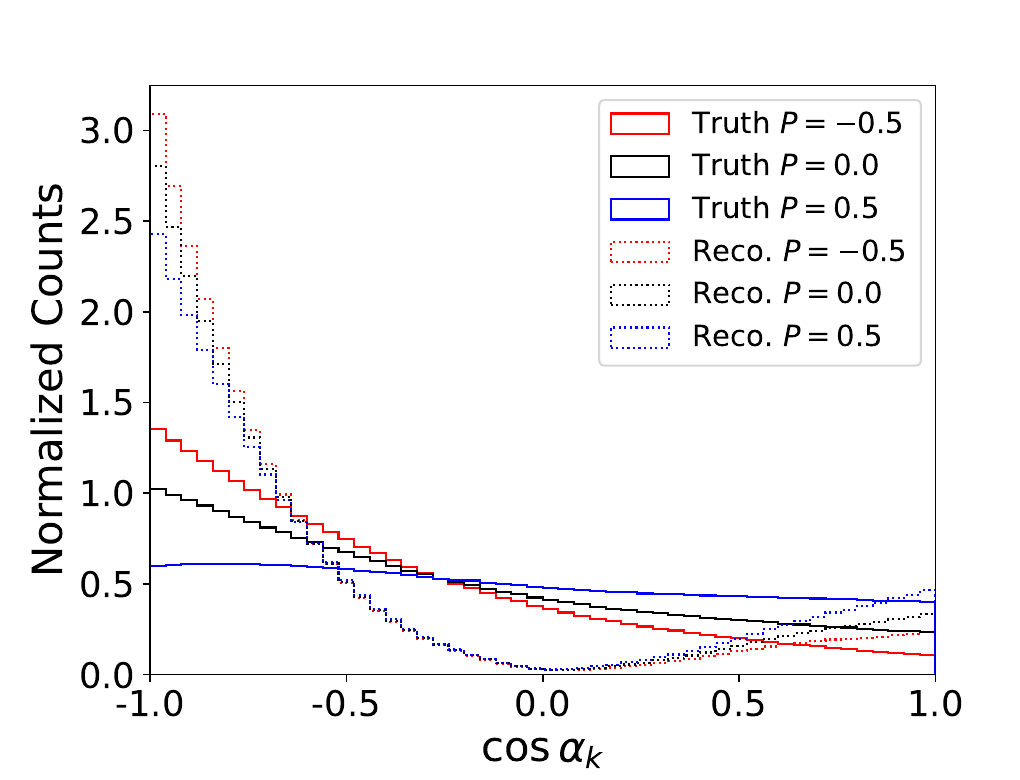}\hspace{0.02\textwidth}%
\includegraphics[trim={1.30cm 0.12cm 0.92cm 1.35cm},clip,width=0.301\textwidth]{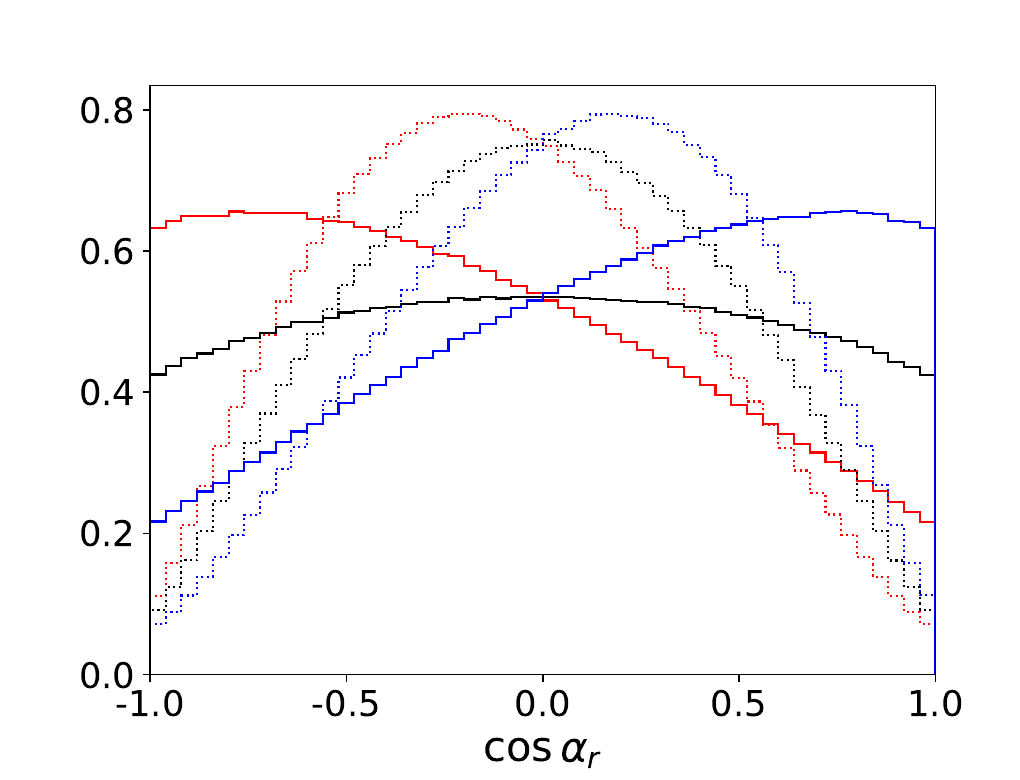}\hspace{0.02\textwidth}%
\includegraphics[trim={1.30cm 0.12cm 0.92cm 1.35cm},clip,width=0.301\textwidth]{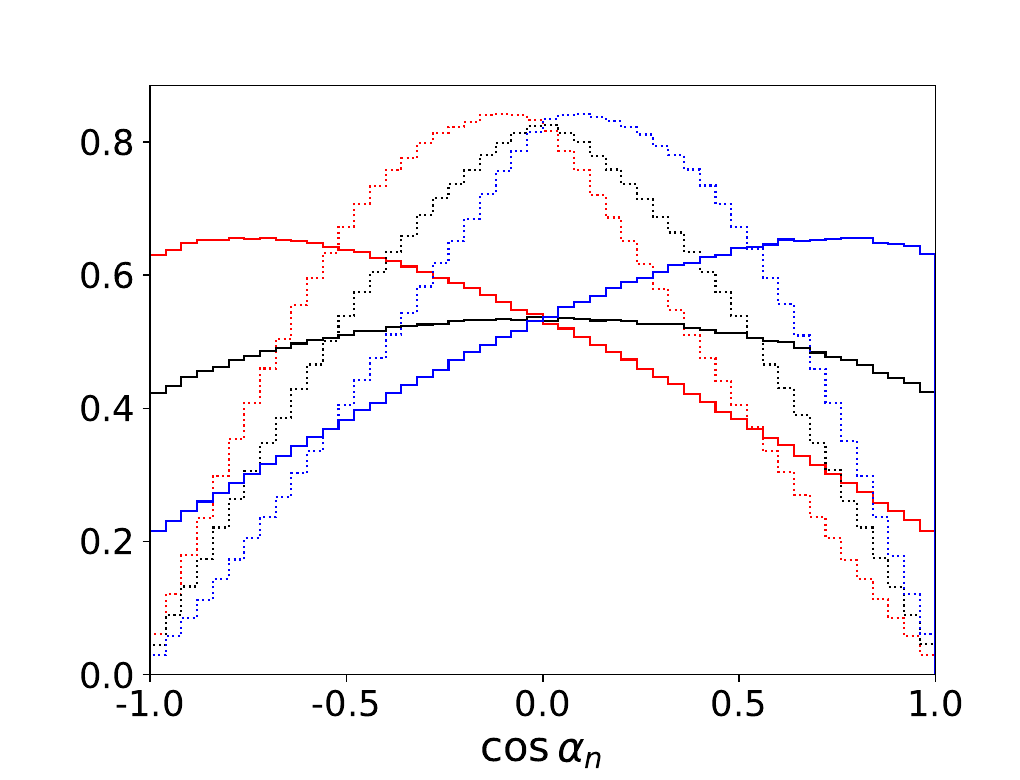}\\[8pt]
\includegraphics[trim={0.40cm 0.12cm 0.92cm 1.35cm},clip,width=0.319\textwidth]{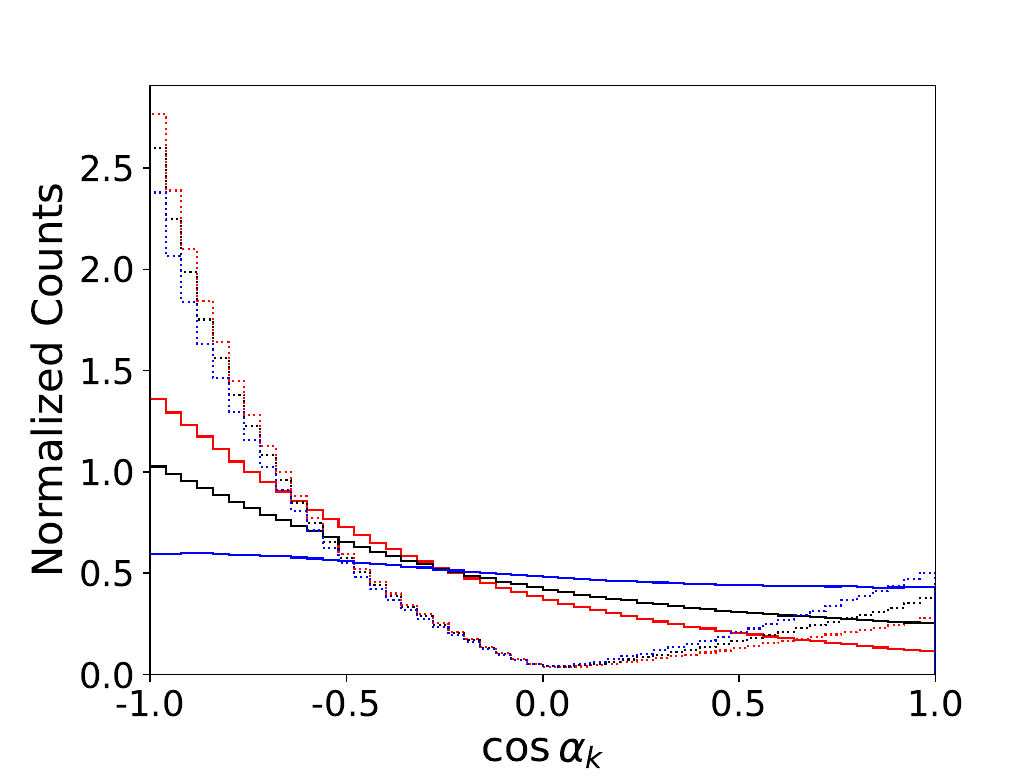}\hspace{0.02\textwidth}%
\includegraphics[trim={1.30cm 0.12cm 0.92cm 1.35cm},clip,width=0.301\textwidth]{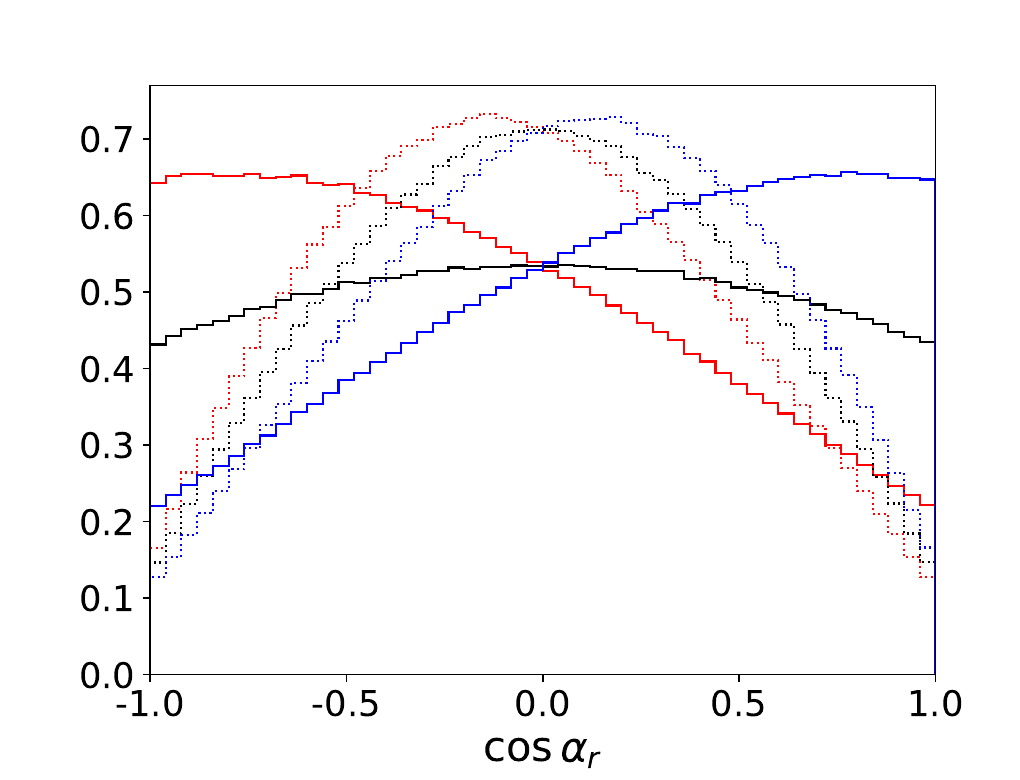}\hspace{0.02\textwidth}%
\includegraphics[trim={1.30cm 0.12cm 0.92cm 1.35cm},clip,width=0.301\textwidth]{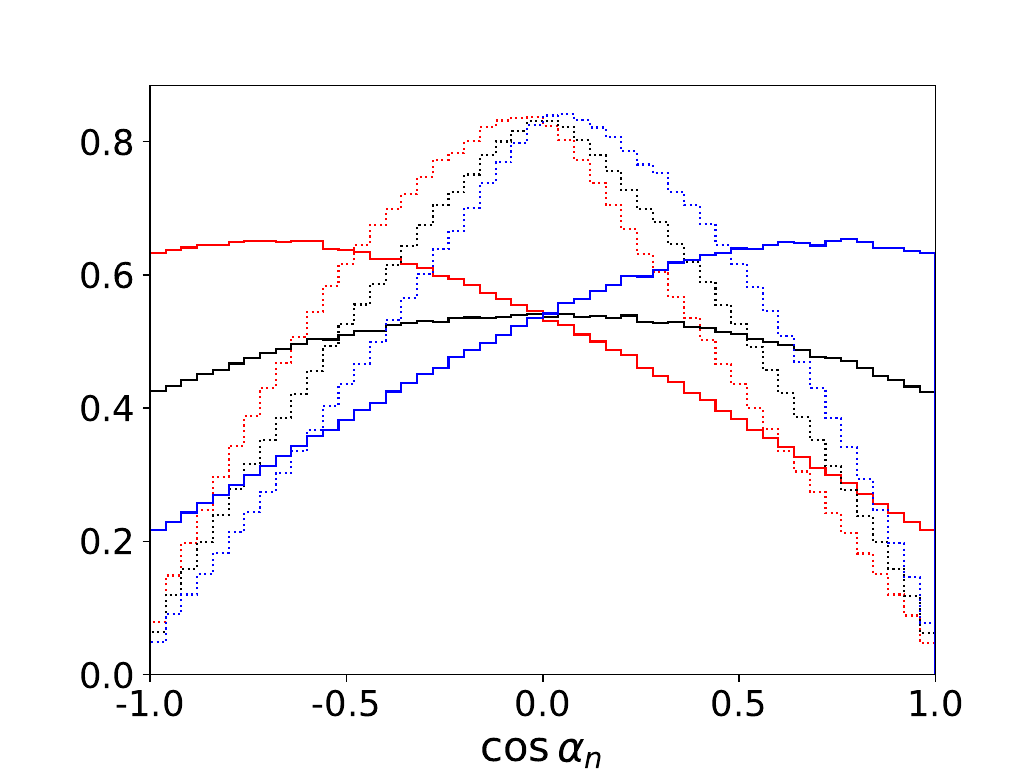}
\caption{Distributions of $\cos\alpha_i$ obtained with the analytical reconstruction for events with $b>0$, compared with the truth-level distributions of the same events, for $P=0$ and $\pm0.5$. The upper (lower) row is without (with) detector effects. The truth-level distributions are sculpted by both the jet $p_T$ requirement and the $b>0$ condition applied to their reconstructed counterparts in these plots.}
\label{fig:cos-dist}
\end{figure*}

Figure~\ref{fig:cos-dist} shows the $\cos\alpha_i$ distributions obtained with the analytical reconstruction for events with $b>0$. The upper row, without detector effects, isolates the intrinsic limitations of the approximation, and the lower row includes the detector effects of Appendix~\ref{app:detector}. We then compute our figure of merit, $N_{3\sigma}$, which is the number of events required to distinguish a $\Lambda_b$ polarization of $P=0.5$ from $P=0$ at the $3\sigma$ level, as described in Appendix~\ref{app:stats}, for the truth-level and the reconstructed distributions. The ratios of $N_{3\sigma}$ to the truth-level value, which quantify the degradation in sensitivity due to imperfect reconstruction, are listed in Table~\ref{tab:numEvt}. They are almost independent of the benchmark value of $P$, although $N_{3\sigma}$ itself depends on it. Even without detector effects, the reconstruction substantially increases the number of events required on the $\hat k$ axis, partly because of the twofold ambiguity, and considerably less on $\hat r$ and $\hat n$. With the detector effects, all three axes degrade substantially further.

The same procedure applied to the angular distributions sensitive to the spin correlations, Eqs.~\eqref{eq:sameAxisDist}--\eqref{eq:diffAxisDist}, yields the spin-correlation entries of Table~\ref{tab:numEvt}. Without detector effects, the coefficients involving the $\hat k$ axis are the most affected, while the $\hat r\hat r$, $\hat n\hat n$ and $\hat n\hat r$ combinations are considerably less affected. With the detector effects, all coefficients degrade far more strongly than the polarization. In the next section we investigate whether neural networks can recover part of this loss in sensitivity.

\section{Neural-network reconstruction}
\label{sec:ml}

In this section, neural networks are used to predict the angles $\alpha_i$ between the neutrino momentum in the $\Lambda_b$ rest frame and the helicity axes directly from the measurable quantities of the event. Two architectures are used: fully connected deep neural networks (DNNs) and a transformer, an architecture widely used in jet physics~\cite{Qu:2022mxj,Mikuni:2025tar}.

\subsection{Input features and preprocessing}
\label{sub:features}

The input features and the training labels are listed in Table~\ref{tab:model}. The features are the measurable quantities relevant to the reconstruction of the semileptonic $\Lambda_b$ decay. They comprise event-level features and the features of the individual constituents of the $\Lambda_b$ jet. The event-level features describe the $\Lambda_b$ jet as a whole, the partner $b$ jet, the muon, the tracks from the $\Lambda_b$ decay, the decay vertices and the MET. Both networks receive the event-level and the constituent features. The DNNs receive them as a single input vector. In the transformer, the constituents pass through the attention layers, and the event-level features are concatenated with the average of the constituent embeddings.

\begin{table*}[t]
\caption{Input features and training labels of the networks. All vectors except the $\MET$ are given in the rotated frame of Sec.~\ref{sub:features}, in spherical coordinates.}
\label{tab:model}
\begin{ruledtabular}
\begin{tabular}{lll}
Type & Variable & Comments\\
\hline
\multicolumn{3}{c}{\textbf{Event-level features}}\\
\hline
\multirow{3}{*}{$\Lambda_b$ jet} & $E_{\rm jet}$, $\vec{p}_{\rm jet}$ & \\
& $E_{\rm jet}'$ & Jet energy with the PV tracks removed\\
& $N_{\rm const}$ & Number of jet constituents\\
\hline
Partner $b$ jet & $E_{b\rm-jet}$, $\vec p_{b\rm-jet}$ & The jet of the other $b$ hadron (Sec.~\ref{sub:pythia-dijet})\\
\hline
Muon & $E_{\mu}$, $\vec{p}_{\mu}$ & \\
\hline
Tracks from the $\Lambda_b$ decay & $\sum_i \vec{p}_i^{\rm trk}$ & Sum over the tracks not from the PV, excluding the muon\\
\hline
\multirow{2}{*}{PV to SV vector} & $|\vec{V}_{\rm SV-PV}|$ & \\
& $\phi_{\rm SV-PV}$ & Azimuth of $\vec V_{\rm SV-PV}$ in the detector frame\\
SV to TV vector & $\vec{V}_{\rm TV-SV}$ & \\
\hline
\multirow{2}{*}{Missing transverse momentum} & $p^{\rm miss}_x$, $p^{\rm miss}_y$ & Components of $\MET$ in the detector frame\\
& $|\MET|$ & Magnitude of $\MET$\\
\hline
Beam axis & $\hat p$ & The $z$ axis of the detector frame, expressed in the rotated frame\\
\hline
\multicolumn{3}{c}{\textbf{Constituent features}}\\
\hline
\multirow{2}{*}{Kinematics} & $\vec p_i$ & Only given for tracks, zero otherwise\\
&$E_i$ & \\
Category & One-hot vector & Hadron ($+$, $-$ or neutral), photon, $e^-$, $e^+$, $\mu^-$, $\mu^+$\\
Vertex origin & Three binary flags & PV, SV or TV (TV tracks are also flagged as SV tracks)\\
\hline
\multicolumn{3}{c}{\textbf{Labels}}\\
\hline
Polarization & $\alpha_i$ & $i=\{ k, n, r\}$\\
\hline
\multirow{2}{*}{Spin correlations (DNN only)} & $\cos\alpha_i^1\cos\alpha_i^2$ & \multirow{2}{*}{The indices 1 and 2 denote the $\Lambda_b$ and $\bar\Lambda_b$ jets.} \\
& $\cos\alpha_i^1\cos\alpha_j^2\pm\cos\alpha_j^1\cos\alpha_i^2$ & \\
\end{tabular}
\end{ruledtabular}
\end{table*}

The constituent features describe the individual particles of the $\Lambda_b$ jet as measured with the detector model of Appendix~\ref{app:detector}. The momentum of a charged constituent is that of its smeared track, while the energy is computed from the momentum under the pion-mass hypothesis. A neutral constituent corresponds to the energy deposited by the neutral particles in a calorimeter cell. The category of a constituent is given as a one-hot vector, so that no ordering is implied between the categories. Charged hadrons are distinguished only by the sign of their charge, since the hadron species are generally not identified at ATLAS and CMS. The photon and neutral-hadron categories correspond to the deposits in the electromagnetic and hadronic calorimeters (Appendix~\ref{sub:tracking}). The vertex flags indicate whether a charged constituent originates from the PV, from the SV or from the TV. Tracks from the TV are also flagged as originating from the SV, since they descend from the $\Lambda_b$. Neutral constituents cannot be assigned to a vertex, and all three of their flags are zero. Only the ten most energetic constituents are used, ordered by decreasing energy. A jet with fewer than ten constituents is padded with zeros, and the padded positions are masked. About 70\% of the jets contain more than ten constituents, but a network trained with all the constituents of the jet reaches the same sensitivity, which indicates that the softer constituents add no useful information.

The features are preprocessed, in the order given below, before being passed to the networks.
\begin{itemize}
\item All vector features other than the MET are given in a rotated frame in which $\vec V_{\rm SV-PV}\parallel\hat z$. The rotation first turns the $\vec V_{\rm SV-PV}$ direction about the $z$ axis until its projection onto the $x$--$y$ plane is aligned with the positive $x$ axis, and then turns it about the $y$ axis until it is aligned with the $z$ axis. Since the rotation differs from event to event, the orientation of the detector frame is retained through two additional features, the azimuth of $\vec V_{\rm SV-PV}$ in the detector frame and the direction of the beam axis in the rotated frame.
These features are needed because the $\hat k$ axis is close to the $\Lambda_b$ flight direction $\hat V_{\rm SV-PV}$, along which the twofold ambiguity in the neutrino momentum lies. The $\hat k$-axis predictions therefore depend on the choice between the two solutions, which the MET helps to resolve (Sec.~\ref{sub:analytical-method}). Because the MET is defined in the transverse plane of the detector, it is not rotated, and these features relate it to the rotated vectors. The beam axis is also needed for the $\hat r$ and $\hat n$ axes, which are constructed from it (Eq.~\eqref{eq:axis_def}).
\item The vectors in the rotated frame are expressed in spherical coordinates, $\left(|\vec p|,~\cos\theta,~\cos\phi,~\sin\phi\right)$. The azimuth enters through its cosine and sine, which avoids the discontinuity of $\phi$ at $\pm\pi$.
\item All continuous features and $N_{\rm const}$ are standardized independently to a mean of zero and a standard deviation of one. The labels are not standardized. A common standardization of all energies and momenta, which preserves their relative scale, was found to perform no better.
\end{itemize}

\begin{table*}[t]
\caption{
Number of events required to distinguish $P_i=0.5$ from $0$ in the polarization case, and $C^{(\pm)}_{ij}=0.25~(0.5)$ from $0$ in the same-axis (different-axis) spin-correlation case at $3\sigma$ significance. The Truth column gives $N_{3\sigma}$ obtained with the true neutrino momentum. The other columns show the factors by which $N_{3\sigma}$ exceeds the truth-level value, for the analytical approximation (Approx.), the DNN and the transformer. Results for each reconstruction method are quoted with and without the smearing that emulates detector effects.
}
\label{tab:numEvt}
\begin{ruledtabular}
\begin{tabular}{lccccccc}
& Truth & \multicolumn{2}{c}{Approx.} & \multicolumn{2}{c}{DNN} & \multicolumn{2}{c}{Transformer}\\\cline{3-4}\cline{5-6}\cline{7-8}
& $N_{3\sigma}$ & No smearing & With smearing & No smearing & With smearing & No smearing & With smearing \\
\hline
\multicolumn{8}{c}{Polarization}\\
\hline
$P_k$        & 97  & 5.4 & 11.7 & 2.4 & 2.7 & 1.8 & 2.3 \\
$P_r$        & 113 & 2.2 & 9.3 & 1.3 & 3.1 & 1.1 & 3.4 \\
$P_n$        & 113 & 2.0 & 5.9 & 1.2 & 2.7 & 1.0 & 2.8 \\
\hline
\multicolumn{8}{c}{Spin correlations}\\
\hline
$C_{kk}$   & 1262 & 11.8 & 41.0 & 4.4 & 5.6 & 2.7 & 4.4 \\
$C_{rr}$   & 1326 & 4.4 & 64.6 & 1.6 & 12.0 & 1.1 & 10.2 \\
$C_{nn}$   & 1324 & 3.5 & 26.2 & 1.6 & 7.9 & 1.1 & 7.0 \\
$C_{kr}^+$ & 645 & 12.8 & 117 & 2.9 & 8.6 & 2.0 & 8.4 \\
$C_{nr}^+$ & 661 & 3.9 & 41.1 & 1.6 & 9.8 & 1.1 & 8.5 \\
$C_{kn}^+$ & 646 & 11.4 & 78.4 & 2.9 & 7.2 & 2.0 & 6.7 \\
\end{tabular}
\end{ruledtabular}
\end{table*}

\subsection{Deep neural networks}
\label{sub:dnn}

\subsubsection{Polarization network}
\label{sub:pol-network}

The polarization network is a fully connected DNN with four hidden layers of decreasing width. Its architecture, activation functions, loss function and training parameters are given in Appendix~\ref{app:dnn-details}. The dataset comprises $10^7$ jets, split into 80\% for training, 10\% for validation and 10\% for testing.

\subsubsection{Spin-correlation network}
\label{sub:spin-network}

For the spin correlations, both the dataset and the network are structured differently. The polarization network processes a single $\Lambda_b$ jet, whereas the spin correlations require the features of both jets. Each vector feature is rotated such that $\vec V_{\rm SV-PV}\parallel\hat z$, using the $\vec V_{\rm SV-PV}$ of the corresponding jet, and the event-level vector features are duplicated and rotated separately according to the $\vec V_{\rm SV-PV}$ of each jet.

The network is trained to predict the products of cosines that enter the spin-correlation distributions (Table~\ref{tab:model}) and, as auxiliary targets, the individual angles $\alpha_i^1$ and $\alpha_i^2$, as in the polarization network. It consists of a single encoder, which is applied to each of the two jets, and two output heads, one for the polarization and one for the spin correlations. Its architecture and loss function are given in Appendix~\ref{app:dnn-details}.
The spin-correlation dataset, selected as described in Sec.~\ref{sub:pythia-dijet}, comprises about $2\times10^6$ events, each containing a $\Lambda_b$ and a $\bar\Lambda_b$. It is split into 70\% for training, 20\% for validation and 10\% for testing.

\subsection{Transformer network}\label{subsec:transformer_impl}

The transformer~\cite{vaswani2017attention} maps each constituent of the $\Lambda_b$ jet to an embedding vector, and self-attention layers let every constituent exchange information with all the others. In each layer, the embedding of every constituent is updated with a weighted sum over the embeddings of all constituents, with weights computed from the embeddings themselves. The resulting embeddings are averaged into a vector that represents the jet, which is combined with the event-level features in a fully connected network that predicts the angles $\alpha_k$, $\alpha_r$ and $\alpha_n$. The attention mechanism, the architecture, the activation functions, the loss function and the training parameters of the transformer are given in Appendix~\ref{app:tf-details}.
The transformer is trained on the same dataset as the DNN.

Unlike the DNN of Sec.~\ref{sub:spin-network}, the transformer is not trained on the spin-correlation sample. Instead, the neutrino angles of the $\Lambda_b$ and $\bar\Lambda_b$ decays in each event are predicted independently by single-$\Lambda_b$ transformers, and the products of the predicted cosines enter the distributions of Eqs.~\eqref{eq:sameAxisDist} and~\eqref{eq:diffAxisDist}. The selection of Sec.~\ref{sub:pythia-dijet} requires $p_T^{\rm jet}>40$~GeV only for the leading jet and $p_T^{\rm jet}>20$~GeV for the subleading one. Therefore, while the leading jet is reconstructed by the network described above, the subleading jet is reconstructed by a network of the same architecture that is trained on a single-$\Lambda_b$ sample with $p_T^{\rm jet}>20$~GeV, which covers the kinematic range of the softer jet. Each network receives the MET of the whole event, which in these events contains the neutrinos of both decays. The spin-correlation results are obtained from $2\times10^5$ events with a $\Lambda_b\bar\Lambda_b$ pair, generated in the same way as the single-$\Lambda_b$ sample.

\begin{figure*}[t]
\vskip 3mm
\centering
\includegraphics[trim={0.31cm 0.41cm 0.34cm 0.29cm},clip,width=0.307\textwidth]{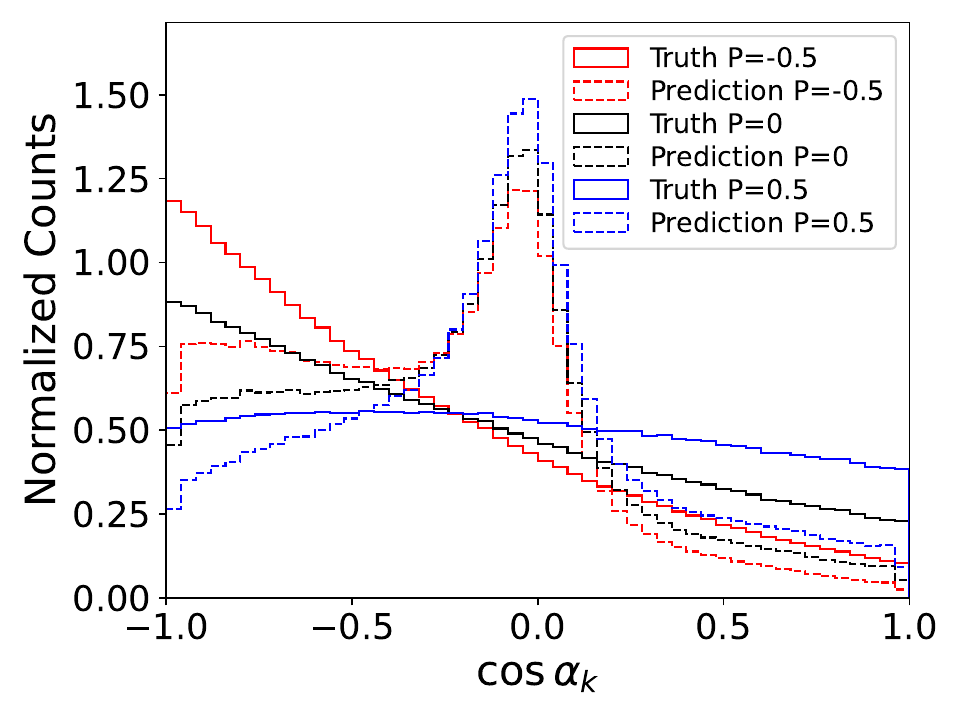}\hfill
\includegraphics[trim={0.31cm 0.41cm 0.34cm 0.29cm},clip,width=0.307\textwidth]{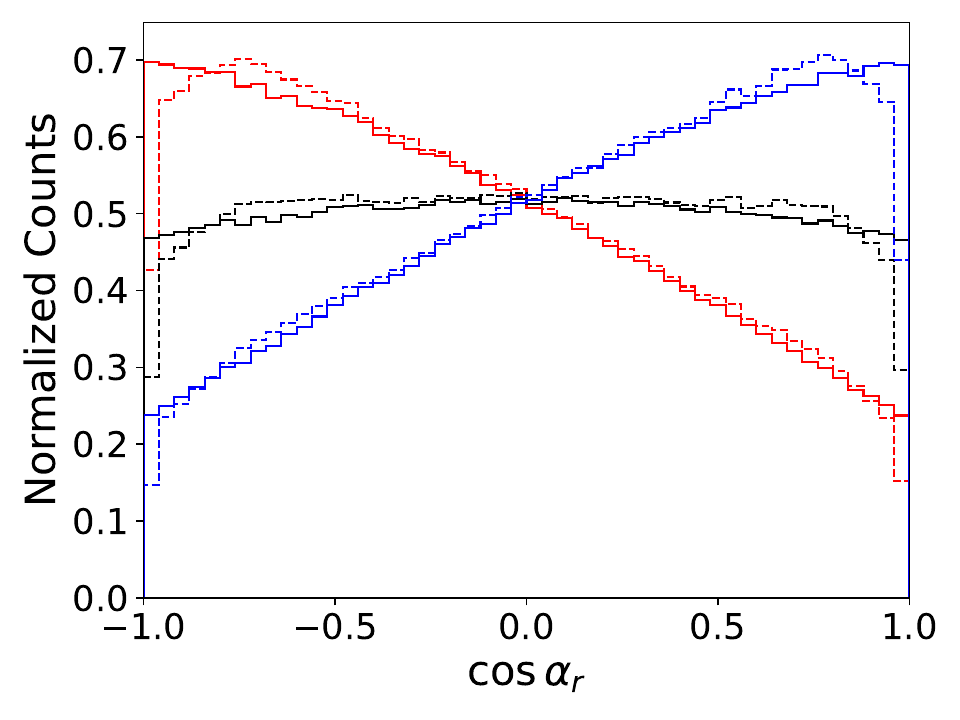}\hfill
\includegraphics[trim={0.31cm 0.41cm 0.34cm 0.29cm},clip,width=0.307\textwidth]{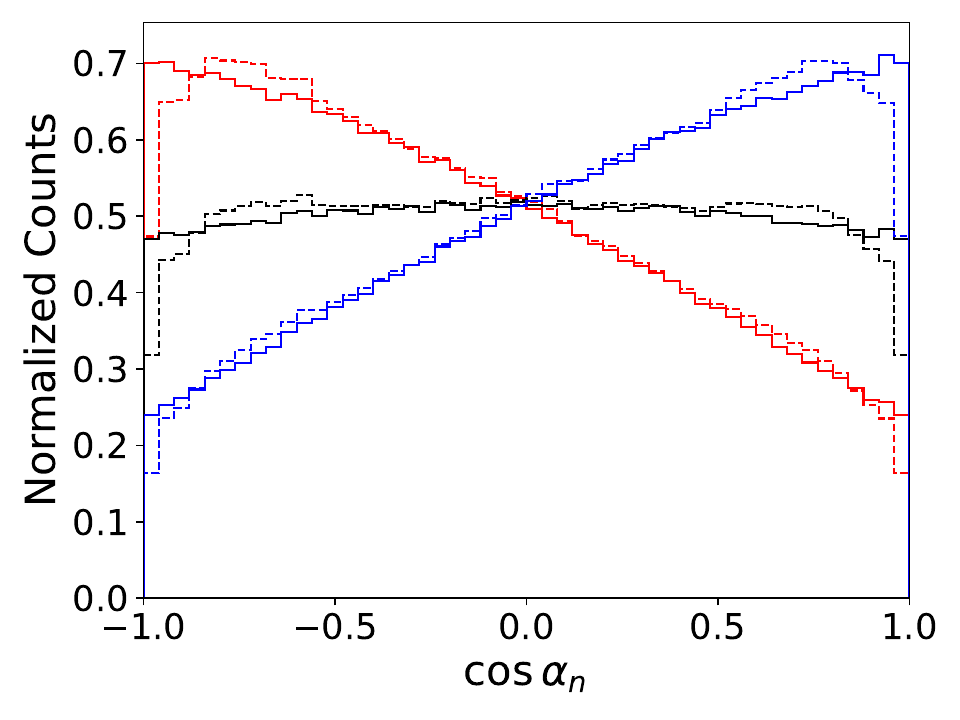}\\[8pt]
\includegraphics[trim={0.31cm 0.41cm 0.34cm 0.29cm},clip,width=0.307\textwidth]{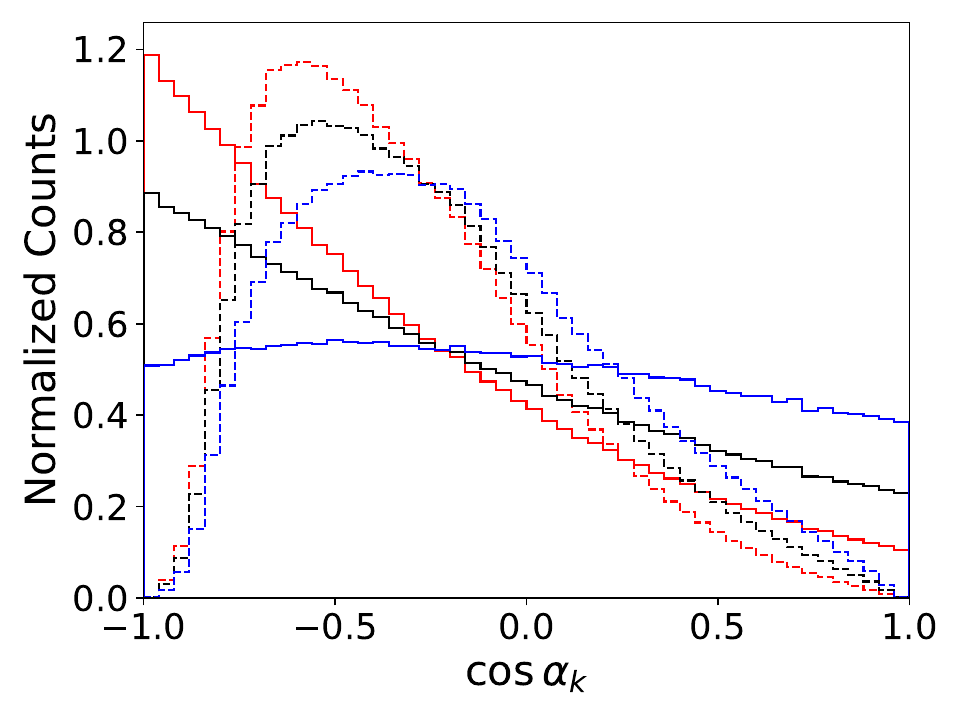}\hfill
\includegraphics[trim={0.31cm 0.41cm 0.34cm 0.29cm},clip,width=0.307\textwidth]{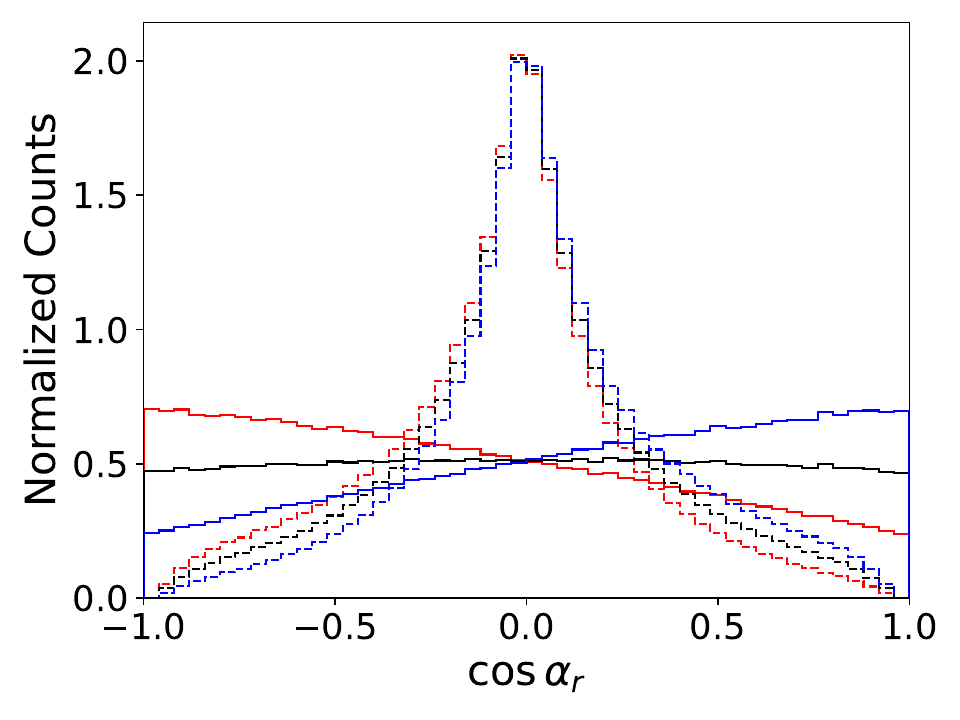}\hfill
\includegraphics[trim={0.31cm 0.41cm 0.34cm 0.29cm},clip,width=0.307\textwidth]{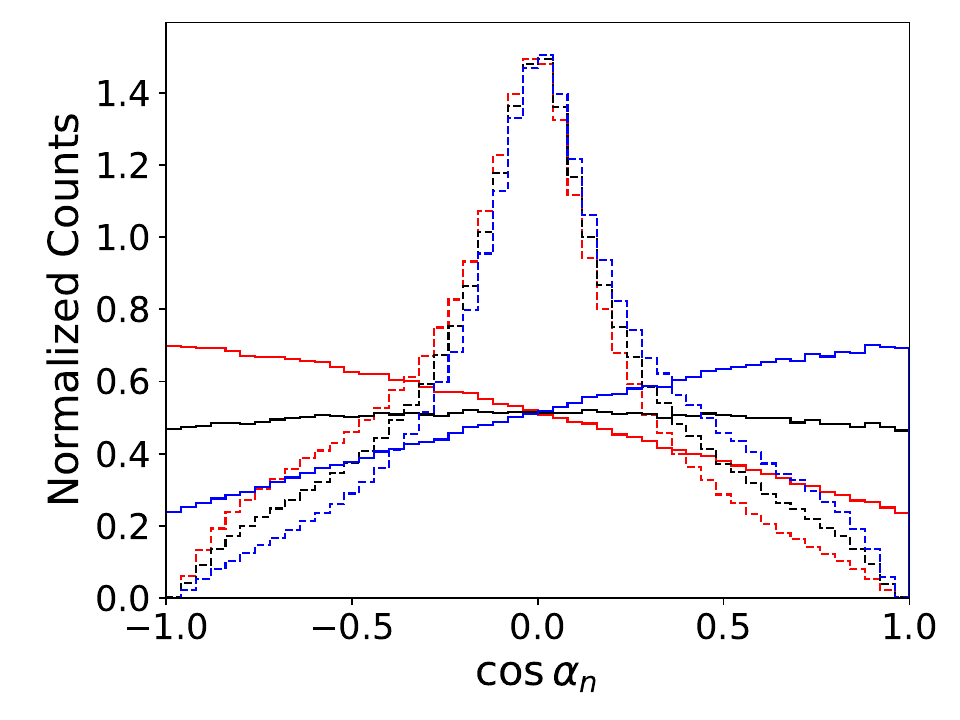}
\caption{Distributions of $\cos\alpha_i$ predicted by the transformer compared with the truth-level distributions (with sculpting due to the jet $p_T$ requirement), for $P=0$ and $\pm0.5$. The upper (lower) row is without (with) detector effects.}
\label{fig:pol_network}
\end{figure*}

\begin{figure*}[t]
\centering
\includegraphics[trim={0.16cm 0.18cm 0.23cm 0.18cm},clip,width=0.306\textwidth]{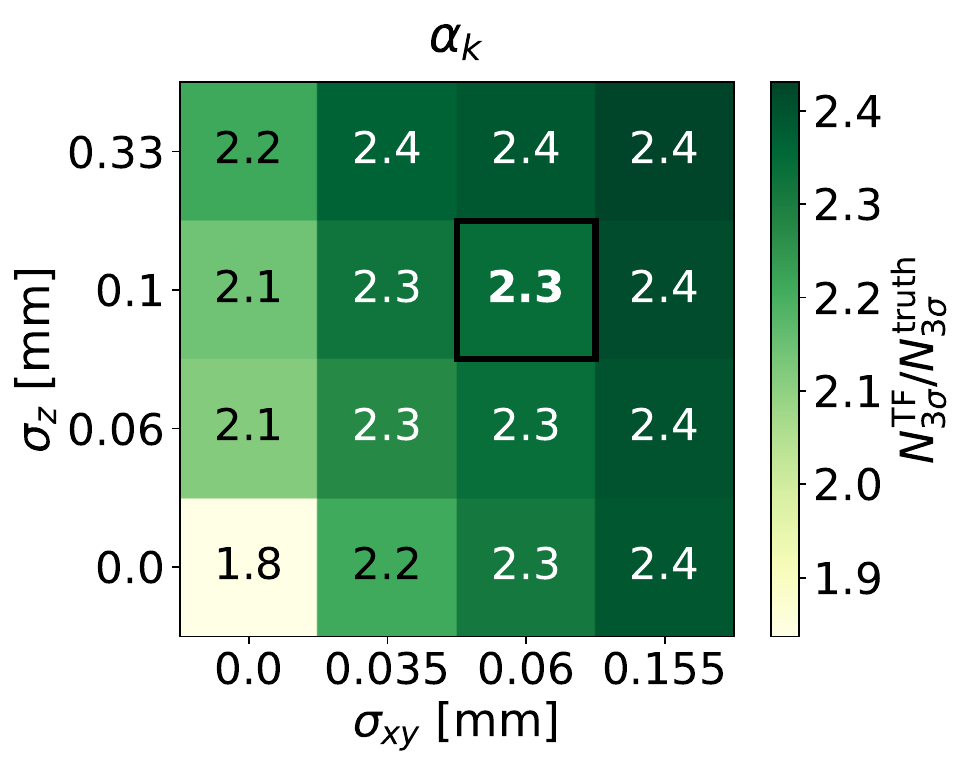}\hfill
\includegraphics[trim={0.16cm 0.18cm 0.23cm 0.18cm},clip,width=0.293\textwidth]{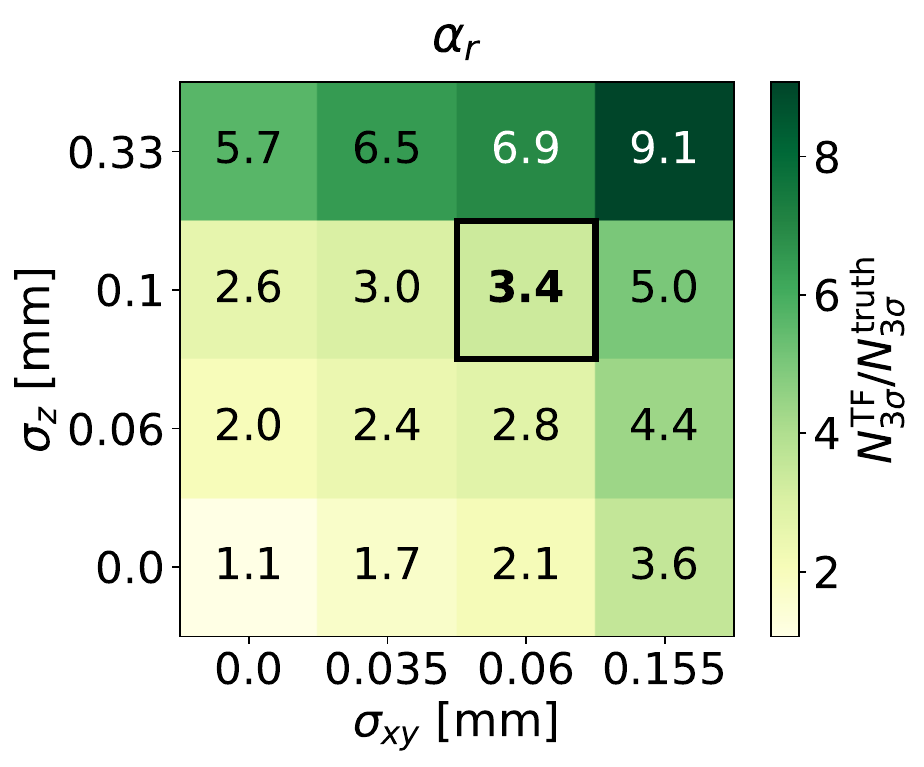}\hfill
\includegraphics[trim={0.16cm 0.18cm 0.23cm 0.18cm},clip,width=0.293\textwidth]{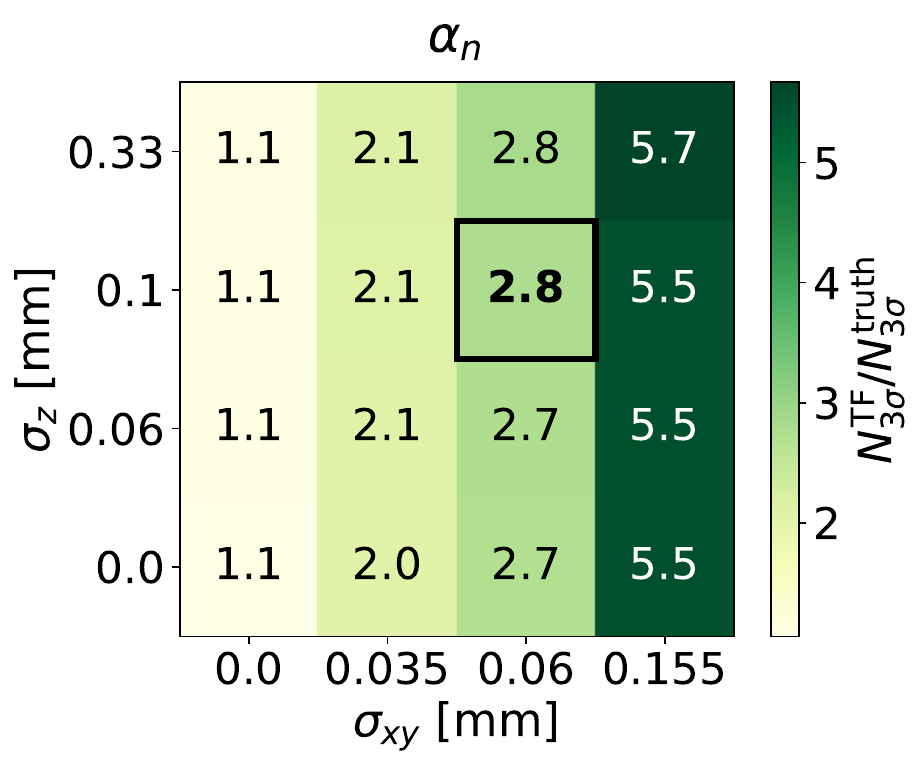}
\caption{Ratio of the $N_{3\sigma}$ obtained with the transformer to the truth-level value, $N^{\rm TF}_{3\sigma}/N^{\rm truth}_{3\sigma}$, for the $\hat k$, $\hat r$ and $\hat n$ axes as a function of the transverse ($\sigma_{xy}$) and longitudinal ($\sigma_z$) vertex position resolutions. The framed cell corresponds to our default values. A separate network is trained for each cell.
The other detector effects are the same in all cells.}
\label{fig:TF_pol_smear}
\end{figure*}

\subsection{Results}
\label{sub:ml-results}

The degradation factors due to imperfect reconstruction, i.e.\ the ratios to the truth-level $N_{3\sigma}$, are listed for both networks in Table~\ref{tab:numEvt}. Both networks recover a large part of the sensitivity lost by the analytical reconstruction, on every axis and for every coefficient. Since the transformer performs better than the DNN on the $\hat k$ axis and for the spin correlations, and similarly to the DNN on the transverse axes, the figures show only the transformer results. The $\cos\alpha_i$ distributions, with and without the detector effects, are shown in Fig.~\ref{fig:pol_network}, together with the truth-level distributions. Without detector effects, both networks nearly reproduce the truth-level $N_{3\sigma}$ on the $\hat r$ and $\hat n$ axes and come considerably closer to it than the analytical reconstruction on $\hat k$. On this axis, which is the most affected by the twofold ambiguity, the transformer requires about 25\% fewer events than the DNN and less than half as many as the analytical reconstruction. With the detector effects, the performance degrades, both in the agreement between the predicted and the truth-level distributions and in terms of $N_{3\sigma}$. The predicted distributions become narrower than the true ones, as expected for a regression whose inputs no longer constrain the angle well. With detector effects, the advantage of the transformer on the $\hat k$ axis persists, whereas on the transverse axes, which are limited by the vertex position resolution, the two networks reach comparable sensitivities.

To study the effect of the vertex position resolution (for the secondary and tertiary vertices), we repeat the study on a grid of resolution values, training a separate network for each grid point. The grid comprises transverse resolutions of 0, 35, \textbf{60} and 155~$\mu$m and longitudinal resolutions of 0, 60, \textbf{100} and 330~$\mu$m, where our default benchmark values are indicated in boldface (see Appendix~\ref{sub:vertexing} for details). The resulting degradation factors for the transformer are shown in Fig.~\ref{fig:TF_pol_smear}. The $\hat n$ axis depends only on the transverse resolution, and the $\hat r$ axis responds similarly to equal transverse and longitudinal resolutions, while the $\hat k$ axis depends only weakly on either. The vertex resolution is thus the limiting detector parameter for the transverse axes but not for the $\hat k$ axis. This behavior is analyzed in Appendix~\ref{app:n-axis}.

\begin{figure*}[t]
\centering
\includegraphics[trim={0.39cm 0.44cm 0.34cm 0.29cm},clip,width=0.363\textwidth]{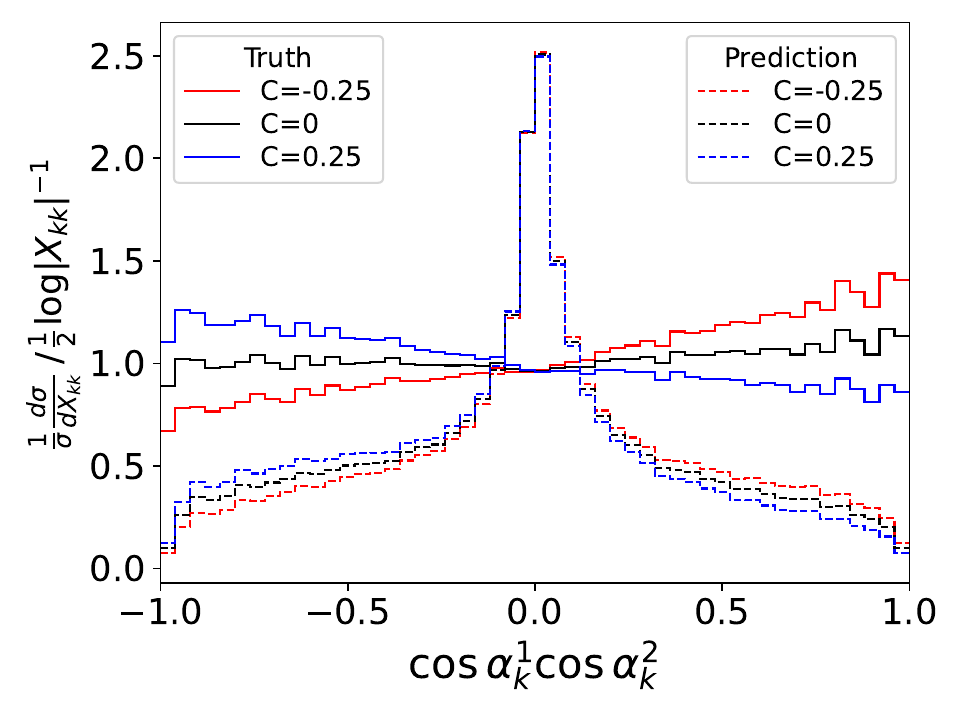}\hspace{0.03\textwidth}%
\includegraphics[trim={0.39cm 0.44cm 0.34cm 0.29cm},clip,width=0.363\textwidth]{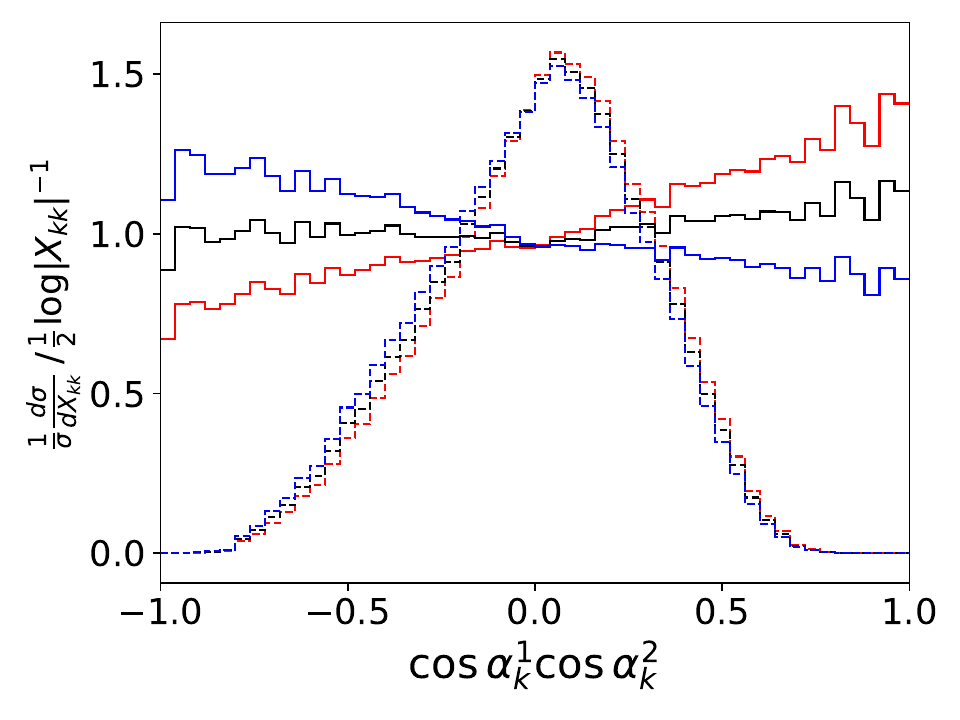}
\caption{Distributions of $X_{kk} = \cos\alpha^1_k\cos\alpha^2_k$ predicted by the transformer, compared with the truth-level distributions (with sculpting due to the jet $p_T$ requirement), for $C_{kk}=0$ and $\pm0.25$. Each distribution is divided by the $C_{kk}=0$ shape $\frac12\log(|X_{kk}|^{-1})$ of Eq.~\eqref{eq:sameAxisDist}, so that, without the sculpting, the truth-level distributions would be the straight lines $1-C_{kk}X_{kk}$. The left (right) panel is without (with) detector effects.}
\label{fig:spinCorr_sameAxis}
\end{figure*}
\begin{figure*}[t]
\centering
\includegraphics[trim={0.16cm 0.18cm 0.23cm 0.18cm},clip,width=0.297\textwidth]{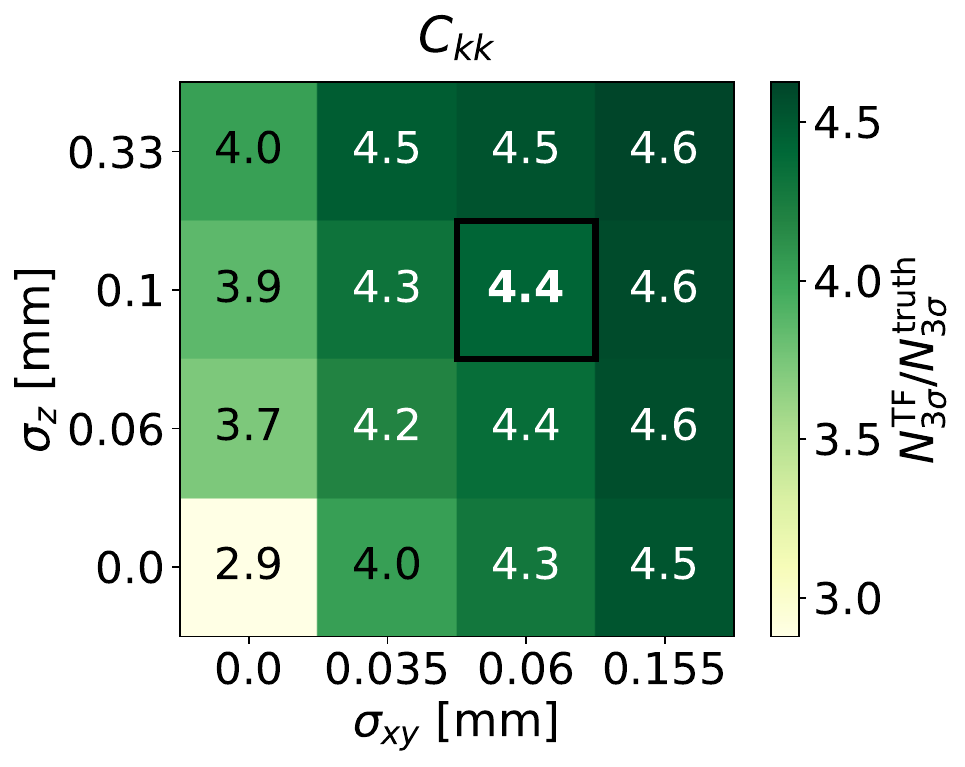}\hfill
\includegraphics[trim={0.16cm 0.18cm 0.23cm 0.18cm},clip,width=0.293\textwidth]{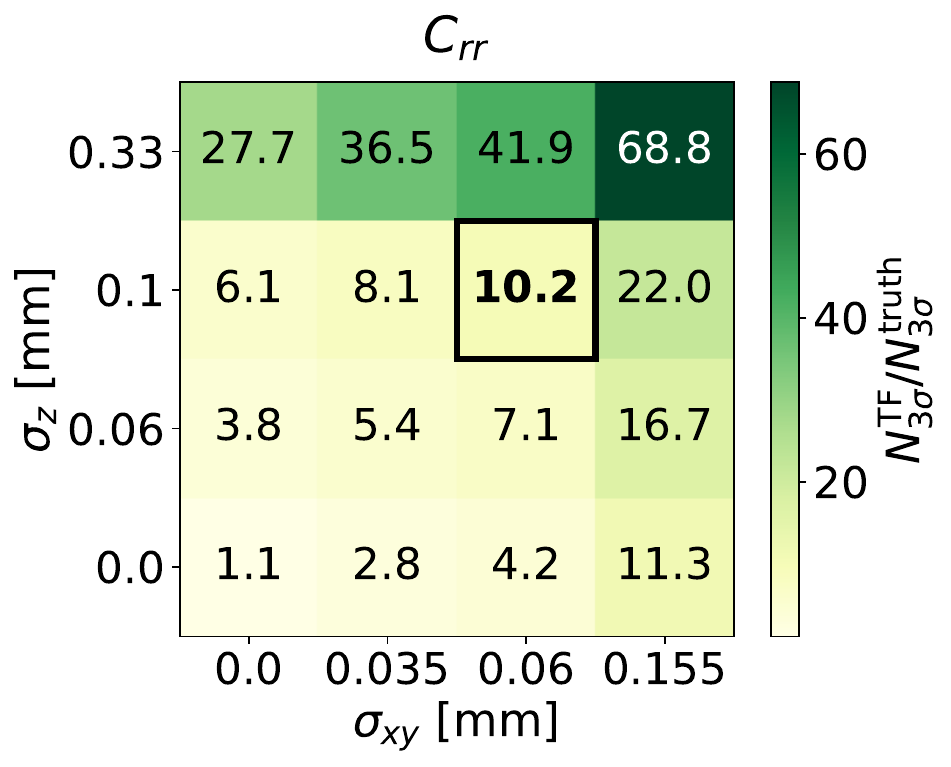}\hfill
\includegraphics[trim={0.16cm 0.18cm 0.23cm 0.18cm},clip,width=0.293\textwidth]{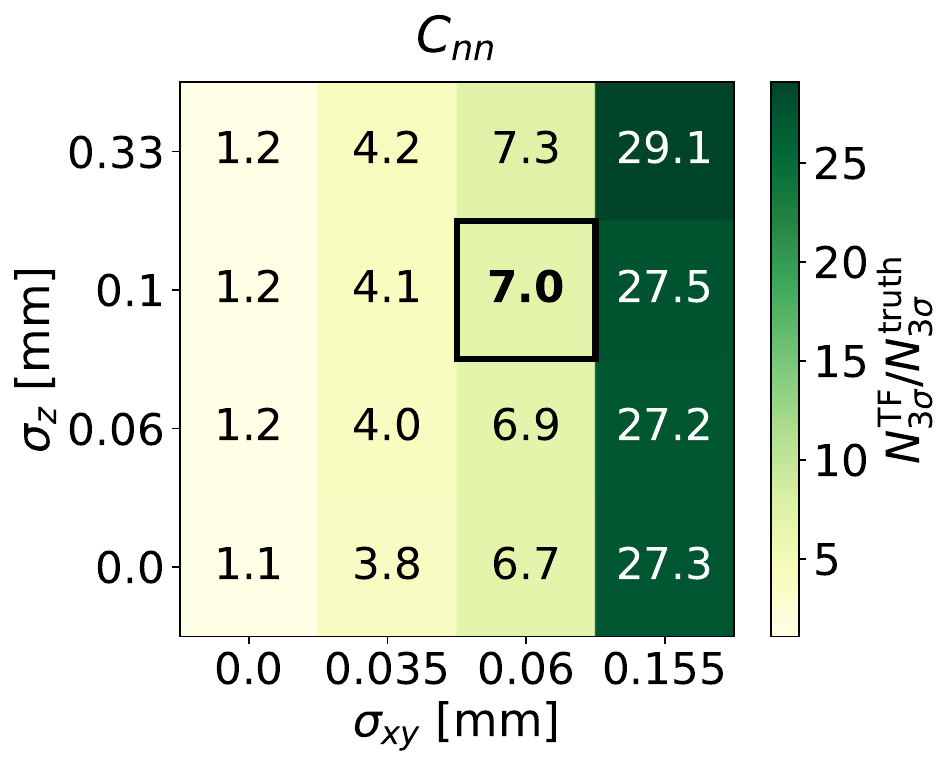}\\[8pt]
\includegraphics[trim={0.16cm 0.18cm 0.23cm 0.18cm},clip,width=0.293\textwidth]{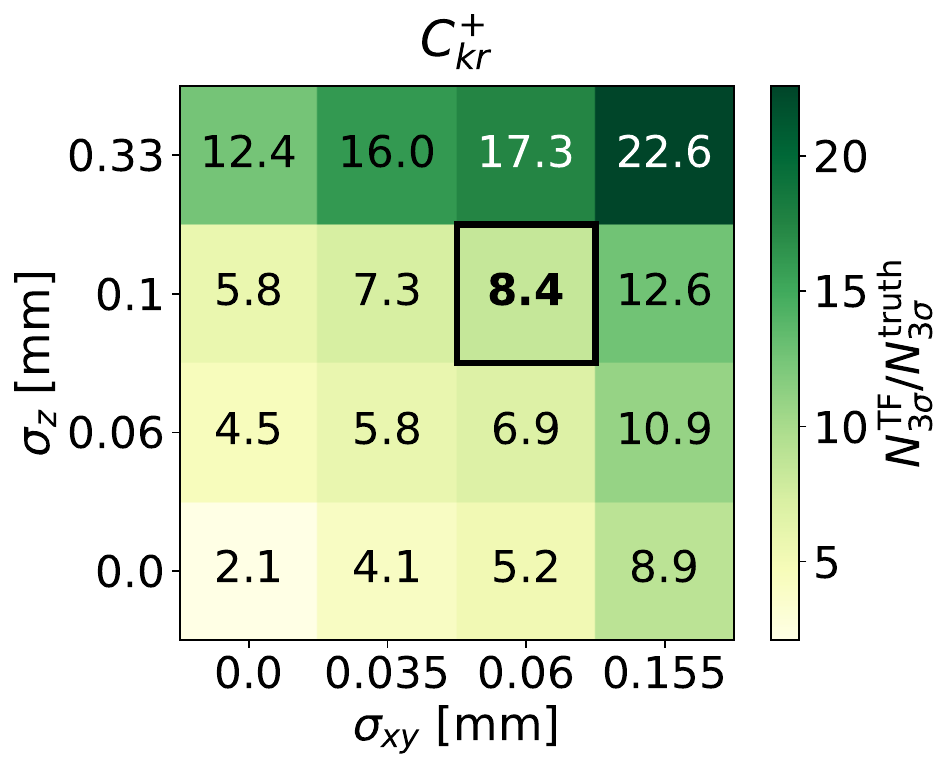}\hfill
\includegraphics[trim={0.16cm 0.18cm 0.23cm 0.18cm},clip,width=0.293\textwidth]{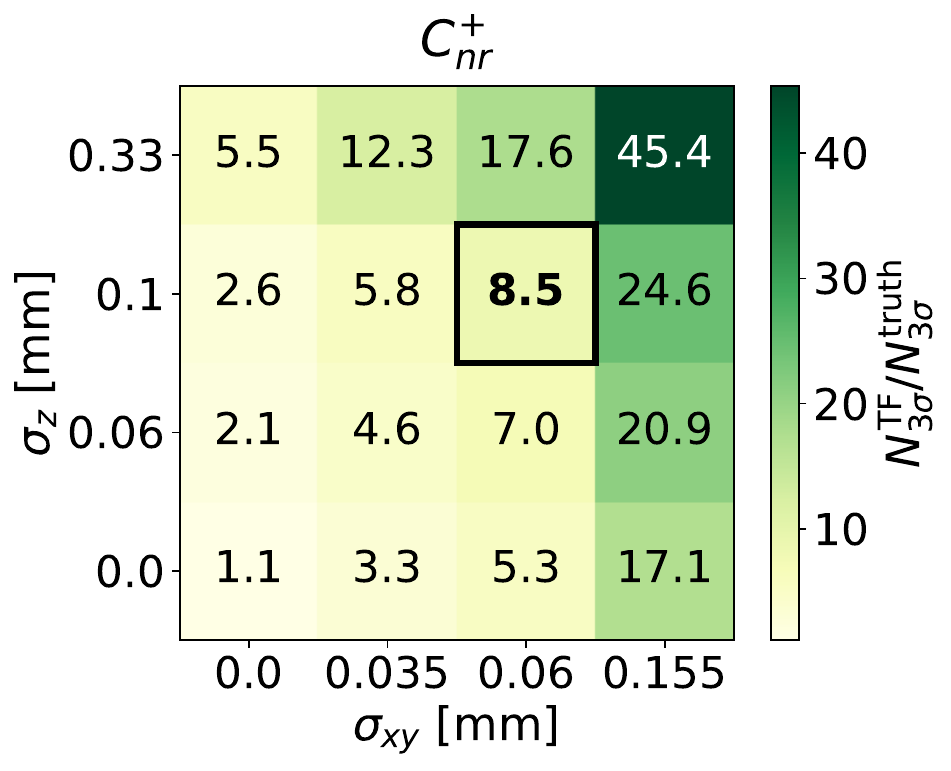}\hfill
\includegraphics[trim={0.16cm 0.18cm 0.23cm 0.18cm},clip,width=0.293\textwidth]{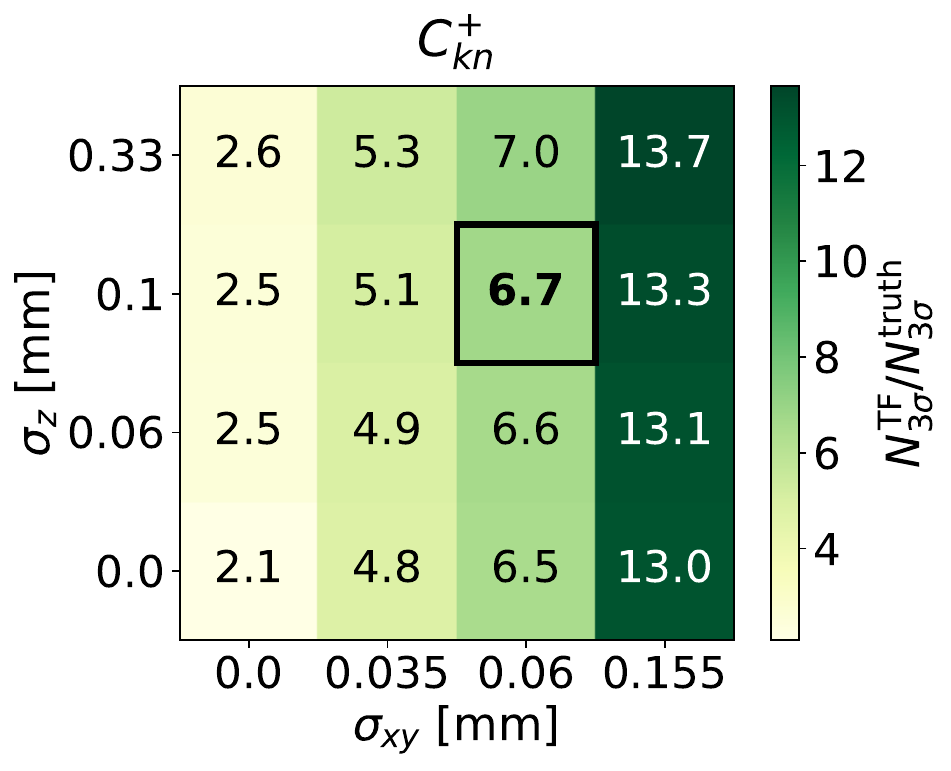}
\caption{Same as Fig.~\ref{fig:TF_pol_smear} for the same-axis (upper row) and different-axis (lower row) spin-correlation coefficients.}
\label{fig:TF_spinCorr_smear}
\end{figure*}

For the spin correlations, the $C_{kk}$ distributions predicted by the transformer are presented in Fig.~\ref{fig:spinCorr_sameAxis} and the degradation factors for the various axis combinations are listed in Table~\ref{tab:numEvt} for both networks. The dependence on the vertex resolution is shown in Fig.~\ref{fig:TF_spinCorr_smear}. Without detector effects, both networks come close to the truth-level sensitivity for the coefficients that do not involve the $\hat k$ axis, and less close for those that do. For the latter, the transformer improves on the DNN, most strongly for $C_{kk}$, although it is trained only on single $\Lambda_b$ decays. Once the detector effects are included, all coefficients require many more events than at truth level, with $C_{kk}$ the least affected for both networks. For the analytical approximation, in contrast, $C_{kr}^+$ and $C_{kn}^+$ are the most affected, and $C_{kk}$ degrades less than $C_{rr}$ but far more than with the networks. The $C_{kk}$ coefficient remains considerably better determined with the transformer than with the DNN, and the other coefficients are determined similarly or slightly better.

\section{Sensitivity projections}
\label{sec:sensitivity}

We now estimate how the degradation factors of Table~\ref{tab:numEvt} affect the projected statistical uncertainties for the measurements of $b$-quark polarization and $b\bar b$ spin correlations at the HL-LHC. We start with the exclusive-selection results of Ref.~\cite{Kats:2023zxb}, which include the detector-object reconstruction efficiencies, the selection efficiencies and the backgrounds estimated in that work. The uncertainties of Ref.~\cite{Kats:2023zxb}, which assume an ideal neutrino reconstruction, are rescaled by the square root of the $N^{\rm TF}_{3\sigma}/N^{\rm truth}_{3\sigma}$ ratios obtained here with the transformer (including the detector effects).
Table~\ref{tab:uncertainties_changes_HL} lists the resulting statistical uncertainties on the polarization components $b_i^\pm$ and the spin-correlation parameters $c_{ij}$ (see Sec.~\ref{sec:observables}) next to the original ones~\footnote{Since the ratios were obtained with a selection that differs from that of Ref.~\cite{Kats:2023zxb} in the muon and jet $p_T$ requirements and in the jet radius, their application to the uncertainties of Ref.~\cite{Kats:2023zxb} assumes that they do not depend strongly on these requirements.}.

The spin correlations expected in QCD $b\bar b$ production at the HL-LHC, with the selection of Ref.~\cite{Kats:2023zxb}, are $c_{kk}\approx-0.97$, $c_{rr}\approx-0.59$ and $c_{nn}\approx0.58$~\cite{Kats:2023zxb}. With the polarization retention factors in the ranges given in Sec.~\ref{sec:intro}, the uncertainties of Table~\ref{tab:uncertainties_changes_HL} then correspond to expected statistical significances of about 4--16 standard deviations for $c_{kk}$, 2--6 for $c_{rr}$ and 3--7 for $c_{nn}$. These significances result from the large number of events, since already at truth level the weights of Eq.~\eqref{eq:sameAxisDist} change the distributions only slightly, and the imperfect reconstruction of the angles dilutes this effect further. A measurement would therefore be sensitive to systematic uncertainties, which are not included here. The polarization of $b$ quarks vanishes at leading order in QCD $b\bar b$ production, so that its measurement in this sample would test this expectation.

\begin{table}[t]
\caption{Projected statistical uncertainties on the $b$-quark polarization and spin correlations in $pp\to b\bar b$ events at the HL-LHC, as estimated in Ref.~\cite{Kats:2023zxb} assuming an ideal reconstruction (``Truth''), and after rescaling by the transformer results of this work. The uncertainties are shown multiplied by the polarization retention factors.}
\label{tab:uncertainties_changes_HL}
\begin{ruledtabular}
\begin{tabular}{rcc}
 & Truth & Reconstruction\\
\hline
\multicolumn{3}{c}{Polarization}\\
\hline
$r_L\,\Delta b_k^\pm$ &\multirow{3}{*}[-2pt]{0.0004} & 0.0006\\
$r_T\,\Delta b_r^\pm$ & & 0.0007\\
$r_T\,\Delta b_n^\pm$ & & 0.0007\\
\hline
\multicolumn{3}{c}{Spin correlations}\\
\hline
$r_L^2\,\Delta c_{kk}$ &\multirow{3}{*}[-2pt]{0.019} & 0.040\\
$r_T^2\,\Delta c_{rr}$ & & 0.061\\
$r_T^2\,\Delta c_{nn}$ & & 0.050\\
\hline
$r_Lr_T\,\Delta c_{kr}$ &\multirow{3}{*}[-2pt]{0.013} & 0.038\\
$r_T^2\,\Delta c_{nr} $ & & 0.038\\
$r_Lr_T\,\Delta c_{kn}$ & & 0.034\\
\end{tabular}
\end{ruledtabular}
\end{table}

\section{Summary and outlook}
\label{sec:conclusions}

In semileptonic $b$-hadron decays, the undetected neutrino presents an obstacle to their reconstruction. The visible decay products, the flight direction measured from the production and decay vertices, and the known hadron mass determine the neutrino momentum only up to a twofold ambiguity and with a sizable uncertainty propagated from the vertex positions. Inside jets, the reconstruction is further complicated by neutral decay products, which cannot be distinguished from neutral fragmentation products. We have studied this reconstruction for semileptonic $\Lambda_b$ decays in $b$ jets under ATLAS- and CMS-like conditions, with the measurement of the polarization and spin correlations of $b$ quarks as the motivating application. We have compared an analytical approximation proposed in previous work~\cite{Galanti:2015pqa} with two neural-network approaches.

We find that the networks, which use the properties of the individual jet constituents in addition to the more coarse-grained handcrafted quantities, reconstruct these decays substantially better than the analytical approximation. Both a fully connected network and a transformer reduce the required number of events for the polarization along every axis and for every spin-correlation coefficient, with the transformer performing best along the jet axis. With our benchmark vertex position resolution, based on projections for the HL-LHC, the networks need a few times as many events as an ideal reconstruction for the polarization, whereas the analytical approximation needs up to an order of magnitude more. For the spin correlations, the networks need up to about an order of magnitude more events, while the analytical approximation needs up to two orders of magnitude more.

The twofold ambiguity lies along the flight direction, which nearly coincides with the jet axis, and therefore mainly affects the angle with respect to this axis. The networks reconstruct this angle much better than the analytical approximation, and almost independently of the vertex position resolution, since it can also be inferred from quantities that do not
depend on the vertex positions. The angles with respect to the transverse axes, in contrast, are limited for any method by the vertex position resolution.

For the measurements of the polarization and spin correlations of $b$ quarks in $b\bar b$ events at the HL-LHC~\cite{Kats:2023zxb}, the network reconstruction increases the projected statistical uncertainties only moderately relative to an ideal reconstruction. The spin-correlation parameter $c_{kk}$ is the most promising nonzero observable, with an expected statistical significance of several standard deviations or more, considerably higher than with the analytical approximation.

Our projections assume somewhat idealized conditions. Pileup, which is not simulated, would degrade the resolution of the missing transverse momentum, which helps to resolve the twofold ambiguity. Backgrounds were assumed to enter only through the sample purity, with their angular distributions taken as those of unpolarized and uncorrelated $\Lambda_b$ decays. The response of the networks to background events has not been studied. No systematic uncertainties were taken into account. An important systematic uncertainty is expected to arise from the modeling of the $b$-quark fragmentation and of the semileptonic $\Lambda_b$ decays in the generator used for training the networks. Since the spin correlations change the reconstructed distributions only slightly, this modeling must be controlled to high precision to measure them.

A full detector simulation, simulated background events and a comparison of different generators are therefore the next steps toward a measurement. It may also be possible to make the neural-network predictions more robust to differences between generators and data by training the networks on mixtures of events from different generators. In data, semileptonic $B$-meson decays in $b$ jets, which are isotropic because the $B$ mesons are spinless, could provide a control sample for the response of the reconstruction to unpolarized decays. The nearly fully left-handed $b$ quarks from top-quark decays could be used to calibrate the longitudinal polarization retention factor together with the reconstruction response along the jet axis. In these events, the missing transverse momentum also contains neutrinos from leptonic $W$ decays, which the networks would have to take into account.

In conclusion, neural networks substantially improve the reconstruction of semileptonic $\Lambda_b$ decays in jets. Their reliability for data, whose fragmentation, decay and detector properties may differ from those of the simulation, remains to be established with control samples such as those discussed above. Once this has been achieved, they could make semileptonic $\Lambda_b$ decays a practical probe of the polarization and spin correlations of $b$ quarks at the LHC.

\section*{Acknowledgments}

This work was supported in part by the Israel Science Foundation (Grant No.~1666/22). Anthropic's large language model Claude was used for code assistance and manuscript editing. All the results and text were verified by the authors, who take full responsibility for the content.

\appendix

\section{Corrections to the Pythia branching ratios}
\label{app:BR-corrections}

To simulate the semileptonic decays of the $\Lambda_b$ more accurately, we modify the branching ratios of the $\Lambda_b$ and of some of the excited $\Lambda_c^+$ states in Pythia, based on the Particle Data Group (PDG) values~\cite{ParticleDataGroup:2026aaa,ParticleDataGroup:2024cfk}. The Pythia and PDG branching ratios, together with the values used in our simulation, are listed in Table~\ref{tab:lamB_decays}. Decays for which neither Pythia nor the PDG lists a branching ratio, including $\Lambda_b\to\Sigma_c(2455)\pi\mu^-\bar\nu$, $\Sigma_c(2520)\pi\mu^-\bar\nu$, $\Lambda_c^+(2765)\mu^-\bar\nu$ and $\Lambda_c^+(2880)\mu^-\bar\nu$, are not simulated as separate channels. All of them lead mainly to a $\Lambda_c^+$ and two pions, and their rate is included in the direct $\Lambda_c^+\pi\pi$ decays described below, whose branching ratios are chosen such that the total equals the central value of the inclusive rate. Their branching ratios are estimated at about 1.0\% for the three $\Sigma_c(2455)\pi$ charge states together, from the ratio to the ground state measured by CDF~\cite{CDF:2008hqh}, 0.2\% for the $\Lambda_c^+(2765)$~\cite{Li:2021qod} and about 0.1\% for the $\Lambda_c^+(2880)$, from the yields observed by LHCb~\cite{LHCb:2017IW}. Semileptonic decays to $D^0p$, which LHCb observed at a small rate~\cite{LHCb:2011leg}, and to $D^+n$, expected by isospin symmetry, contain no $\Lambda_c^+$ and do not pass the exclusive selection.

\begin{table*}[tbp]
\caption{Decay channels of the $\Lambda_b$ and of the excited $\Lambda_c^+$ baryons in the simulation, with the default Pythia branching ratios, the PDG values~\cite{ParticleDataGroup:2024cfk,ParticleDataGroup:2026aaa} and the values used in this work.}
\label{tab:lamB_decays}
\begin{ruledtabular}
\begin{tabular}{llccc}
\multicolumn{2}{c}{Decay}& Pythia (\%) & PDG (\%)& Our BR (\%)\\
\hline
\multirow{6}{*}{$\Lambda_b\to$}& $\Lambda_c^+\mu^-\bar \nu$& $5.5$ & $6.2^{+1.4}_{-1.3}$ & $6.2$\\
& $\Lambda_c^+(2625)\mu^-\bar\nu$& $1.0$ & $1.3^{+0.6}_{-0.5}$ & $1.3$\\
& $\Lambda_c^+(2595)\mu^-\bar\nu$& $1.3$ & $0.8^{+0.4}_{-0.3}$& $0.8$\\
& $\Lambda_c^+\pi^+\pi^-\mu^-\bar \nu$ & &$5.6\pm3.1$\\
& $\Lambda_c^+\pi^+\pi^-\mu^-\bar \nu$ (direct)& & &$1.7$\\
& $\Lambda_c^+\pi^0\pi^0\mu^-\bar \nu$ (direct)& & &$0.9$\\
\hline
\multirow{4}{*}{$\Lambda_c^+(2625)\to$} & $\Lambda_c^+\pi^-\pi^+$ & 66.0 & $50\pm7$ & 66.0\\
& $\Lambda_c^+\pi^0$ & 33.0 & $<50$ &\\
& $\Lambda_c^+\pi^0\pi^0$ & &$41\pm6$& 33.0\\
& $\Lambda_c^+\gamma$ & 1.0 & $<26$ &1.0\\
\hline
\multirow{6}{*}{$\Lambda_c^+(2595)\to$} & $\Sigma_c^{++}\pi^-$ & 24.0 &$24\pm7$ & \multirow{6}{*}{Same as Pythia}\\
&$\Sigma_c^0\pi^+$ & 24.0&$24\pm7$\\
& $\Lambda_c^+\pi^-\pi^+$ & 18.0 &$18\pm10$\\
&$\Sigma_c^+\pi^0$ & 24.0\\
& $\Lambda_c^+\pi^0\pi^0$ & 9.0\\
& $\Lambda_c^+\gamma$ & 1.0\\
\end{tabular}
\end{ruledtabular}
\end{table*}

The table includes the direct decay chains $\Lambda_b\to\Lambda_c^+\pi^+\pi^-\mu^-\bar \nu$ and $\Lambda_b\to\Lambda_c^+\pi^0\pi^0\mu^-\bar \nu$, neither of which is included in Pythia by default or measured separately. To estimate their branching ratios, we subtract the measured exclusive modes from the inclusive branching ratio $\BR(\Lambda_b\to\Lambda_c^+\ell^-\bar\nu+{\rm anything})$~\cite{ParticleDataGroup:2026aaa}. This branching ratio comprises all final states with a $\Lambda_c^+$, including the decays through the $\Sigma_c(2455)$ and $\Sigma_c(2520)$ states, which decay to $\Lambda_c^+\pi$ with a branching ratio close to 100\%~\cite{ParticleDataGroup:2026aaa}, and the decays of the excited $\Lambda_c^+$ states into a $\Lambda_c^+$ and two pions. The PDG value of 5.6\% for $\Lambda_b\to\Lambda_c^+\pi^+\pi^-\ell^-\bar\nu$ is not used, since it is derived from the DELPHI measurement of the ground-state fraction of the semileptonic rate and therefore contains all contributions other than the ground state~\cite{DELPHI:2003qft,ParticleDataGroup:2026aaa}.
With $\BR(\Lambda_b\to \Lambda_c^+\mu^-\bar\nu_\mu+{\rm anything})=(10.9\pm2.2)\%$ and $\BR(\Lambda_b\to\Lambda_c^+\mu^-\bar\nu)=(6.2^{+1.4}_{-1.3})\%$, we obtain
\begin{align}
&\BR\left(\Lambda_b\to\Lambda_c^+\mu^-\bar\nu~+~\pi^+\pi^-/\pi^0\pi^0\right) \nonumber\\
&\quad= \BR(\Lambda_b\to \Lambda_c^+\mu^-\bar\nu+{\rm anything}) \nonumber\\
&\qquad- \BR\left(\Lambda_b\to\Lambda_c^+\mu^-\bar\nu\right) \nonumber\\
&\qquad- \BR\left(\Lambda_b\to\Lambda_c^+(2625)\mu^-\bar\nu\right)\nonumber\\
&\qquad- \BR\left(\Lambda_b\to\Lambda_c^+(2595)\mu^-\bar\nu\right)\nonumber\\
&\quad= 0.109-0.062-0.013-0.008 \approx 0.026.
\label{eq:BR_pipi}
\end{align}
This value has an uncertainty of about $0.03$ and is compatible with zero. A nonzero value is nevertheless expected. The heavy-quark expansion predicts $(10.3\pm0.2)\%$ for the inclusive rate into all charm final states~\cite{Bernlochner:2022hyz}, and lattice QCD predicts about $(5.3\pm0.3)\%$ for the ground state at $|V_{cb}|=0.041$~\cite{Detmold:2015aaa}. Subtracting the ground state and the $\Lambda_c^+(2595)$ and $\Lambda_c^+(2625)$ modes of Table~\ref{tab:lamB_decays} ($2.1^{+0.7}_{-0.6}\%$) from the inclusive rate leaves about $2.9^{+0.7}_{-0.8}\%$, consistent with Eq.~\eqref{eq:BR_pipi}. A small part of this remainder belongs to the $D^0p$ and $D^+n$ final states, which contain no $\Lambda_c^+$.
Isospin symmetry gives
\begin{equation}
\BR\left(\Lambda_b\to\Lambda_c^+\mu^-\bar\nu\pi^+\pi^-\right) \simeq 2\times\BR\left(\Lambda_b\to\Lambda_c^+\mu^-\bar\nu\pi^0\pi^0\right).
\end{equation}
Therefore,
\begin{equation}
\begin{gathered}
\BR\left(\Lambda_b\to\Lambda_c^+\mu^-\bar\nu\pi^+\pi^-\right) \approx 1.7\%,\\
\BR\left(\Lambda_b\to\Lambda_c^+\mu^-\bar\nu\pi^0\pi^0\right) \approx 0.9\%.
\end{gathered}
\end{equation}

We also modify the decay channels of the $\Lambda_c^+(2625)$. The Pythia decay table for the $\Lambda_c^+(2625)$ includes a channel with a single $\pi^0$, which is forbidden by isospin conservation. We correct it to $\Lambda_c^+(2625)\to\Lambda_c^+\pi^0\pi^0$, with a branching ratio of 33\%, and keep the Pythia branching ratios of 66\% for $\Lambda_c^+(2625)\to\Lambda_c^+\pi^+\pi^-$ and 1\% for the decay mode with a $\gamma$. The ratio of the two $\pi\pi$ modes here corresponds to an isospin-0 $\pi\pi$ final state with equal phase space for the two modes.

\section{Detector resolution emulation}
\label{app:detector}

\subsection{Tracking and calorimetry}
\label{sub:tracking}

Charged particles within the tracker acceptance have their momenta smeared according to the track-parameter resolutions in Table~\ref{tab:resolution}.

For calorimetry, the $\eta\times\phi$ plane is divided into cells of the granularity of the electromagnetic or hadronic calorimeter. The energy deposited in a cell by all the relevant particles is smeared according to the resolution in Table~\ref{tab:resolution}. As in particle-flow reconstruction, the energy of the charged particles measured by the tracker is then subtracted from the energy of the cell. The remainder is assigned to a single object that represents the untracked particles of the cell.

In the jet and MET reconstruction, the tracked charged particles enter through their measured momenta and the untracked particles through the calorimeter objects.

\begin{table}[tbp]
\small
\caption{Detector resolutions. The $p_T$ dependence of the track-parameter resolutions is obtained by fitting the data points of Ref.~\cite{ATLAS:2010ylv}, which does not provide a parameterization. Both $p_T$ and $E$ are in GeV.}
\label{tab:resolution}
\begin{ruledtabular}
\begin{tabular}{lll}
Parameter & Parameterization & Source\\
\hline
\multicolumn{3}{c}{Tracker}\\
\hline
$\sigma\left(1/p_T\right)$ & $0.01/p_T\oplus0.0005\,\text{GeV}^{-1}$ & Ref.~\cite{Kogler:2018hem}, Table~1\\
$\sigma(\theta)$ [mrad]& $3.5/p_T\oplus0.9$ &Ref.~\cite{ATLAS:2010ylv}, Fig.~21\\
$\sigma(\phi)$ [mrad]& 4.0$/p_T\oplus0.1$ &Ref.~\cite{ATLAS:2010ylv}, Fig.~21\\
\hline
\multicolumn{3}{c}{Electromagnetic calorimeter}\\
\hline
granularity & $0.025\times 0.025$ & \multirow{2}{*}{Ref.~\cite{Kogler:2018hem}, Table~1} \\
$\sigma(E)/E$ &$10\%/\sqrt E\oplus 0.2\%$ \\
\hline
\multicolumn{3}{c}{Hadronic calorimeter}\\
\hline
granularity & $0.1\times 0.1$ & \multirow{2}{*}{Ref.~\cite{Kogler:2018hem}, Table~1}\\
$\sigma(E)/E$ & $50\%/\sqrt E\oplus 5\%$ \\
\end{tabular}
\end{ruledtabular}
\end{table}

\subsection{Vertex resolution}
\label{sub:vertexing}

The vertex positions are taken from the simulation truth and their finite resolution is emulated by smearing. The resolution affects the two displacement vectors, $\vec V_{\rm SV-PV}$ from the primary vertex to the $\Lambda_b$ decay vertex and $\vec V_{\rm TV-SV}$ from the SV to the TV, at which the charmed hadron decays.

Little public information is available on the resolution of secondary vertices, which are reconstructed as part of $b$ tagging~\cite{ATLAS:2019bwq,CMS:2017wtu}. For the PV position in ATLAS at $\sqrt{s}=13$~TeV, Fig.~9 of Ref.~\cite{ATL-PHYS-PUB-2015-026} gives resolutions of 20--155~$\mu$m in the transverse plane and 40--330~$\mu$m along the beam axis, depending on the track multiplicity. These values are expected to improve at the HL-LHC~\cite{ATL-PHYS-PUB-2019-005}. CMS projects 10--60~$\mu$m and 15--100~$\mu$m, respectively, for its upgraded tracker~\cite{CERN-LHCC-2017-009}. We therefore use the PV resolution of Ref.~\cite{CERN-LHCC-2017-009} for a low track multiplicity, namely $60~\mu$m for each transverse coordinate and $100~\mu$m for the longitudinal coordinate, as a proxy for the SV and TV resolutions. Since these are very rough estimates, results are also presented for a range of smearing widths. The uncertainty of the PV itself, which is reconstructed from many tracks, is neglected.

\section{Statistical figure of merit}
\label{app:stats}

For both the analytical reconstruction and the neural networks, we determine the number of events $N_{Z\sigma}$ required to distinguish a polarized (or spin-correlated) hypothesis, with distribution $p(x)$, from the unpolarized one, with distribution $q(x)$, at a significance of $Z$ standard deviations. Here $x=\cos\alpha_i$ for the polarization, and $x=\cos\alpha_i^1\cos\alpha_i^2$ or $x=\cos\alpha_i^1\cos\alpha_j^2\pm\cos\alpha_j^1\cos\alpha_i^2$ for the spin correlations. We use the per-event log-likelihood ratio $\mathcal{L}(x)=\log[p(x)/q(x)]$, evaluated on the normalized binned distributions, with the means $\mu_p=E_p[\mathcal{L}]$ and $\mu_q=E_q[\mathcal{L}]$ and the variance $V_q=E_q[(\mathcal{L}-\mu_q)^2]$. The sum of $\mathcal{L}$ over $N$ independent events is approximately Gaussian, with mean $N\mu_p$ under the polarized hypothesis and with mean $N\mu_q$ and variance $NV_q$ under the unpolarized one. Requiring the two means to be separated by $Z$ standard deviations gives
\begin{equation}
N_{Z\sigma} = \frac{Z^2V_q}{\left|\mu_p-\mu_q\right|^2}.
\label{eq:N_KL}
\end{equation}
These values of $N_{Z\sigma}$ refer to a pure $\Lambda_b$ signal sample. A background distributed as unpolarized and uncorrelated $\Lambda_b$ decays (Sec.~\ref{sec:observables}) dilutes the coefficients by the purity $f$ of Eq.~\eqref{eq:P,C}. Since $N_{Z\sigma}$ is the total number of selected events, including the background events, it then scales as $1/f^2$, with $f\sim66\%~(44\%)$ for the polarization (spin-correlation) selection of Ref.~\cite{Kats:2023zxb}. This factor cancels in the ratios of Table~\ref{tab:numEvt}.

When the reconstruction degrades for well-defined subsets of the events, such as the events with $b<0$ in Sec.~\ref{sec:analytical}, the subsets are treated as separate channels instead of being merged into a single histogram. With $c$ denoting the channel, $f_c^{p}$ and $f_c^{q}$ its share of the sample under the two hypotheses, and $\mathcal{L}(x,c)=\log\frac{f^p_c\,p_c(x)}{f^q_c\,q_c(x)}$, the expressions above become
\begin{align}
\mu_{p} &= \sum_c f^p_c\left(\lambda_c+\mu^c_{p}\right),\qquad
\mu_{q} = \sum_c f^q_c\left(\lambda_c+\mu^c_{q}\right),\nonumber\\
V_q &= \sum_c f^q_c\left[V^c_q+\left(\lambda_c+\mu^c_q-\mu_q\right)^2\right],
\qquad \lambda_c=\log\frac{f^p_c}{f^q_c},
\label{eq:N_KL_split}
\end{align}
where $\mu^c_{p,q}$ and $V^c_q$ are evaluated within channel $c$, and $N_{Z\sigma}$ is still given by Eq.~\eqref{eq:N_KL}. These expressions follow from $\mathcal{L}(x,c)=\lambda_c+\log[p_c(x)/q_c(x)]$. The means $\mu_p$ and $\mu_q$ are the averages of the channel means, weighted by the channel fractions under the respective hypothesis. The variance $V_q$ follows from the law of total variance: its first term is the average of the variances within the channels, and its second term is the variance of the channel means. For a given channel $c$, the fractions $f^p_c$ and $f^q_c$ are not equal, since whether $b<0$ depends on the event kinematics and hence on $\cos\alpha$. The channel populations therefore shift with the polarization, and the $\lambda_c$ term accounts for this shift. For a single channel, or for channels of identical shape and population, Eq.~\eqref{eq:N_KL_split} reduces to the single-channel expressions.

Throughout the paper we use $Z=3$ and denote by $N_{3\sigma}$ the number of events required to distinguish the polarized from the unpolarized hypothesis at the $3\sigma$ level.

\section{Effect of the vertex resolution on the decay-angle reconstruction}
\label{app:n-axis}

The dependence of the reconstructed decay angles on the vertex resolution, which is seen for the transformer in Fig.~\ref{fig:TF_pol_smear}, can be understood from the analytical reconstruction of Sec.~\ref{sub:analytical-method}. In this reconstruction, the vertices enter only through the flight direction $\vec e_\parallel$, the unit vector along $\vec V_{\rm SV-PV}$, whereas the helicity axes are built from the jets and the beam axis. The boost from the laboratory to the $\Lambda_b$ rest frame is along the flight direction and leaves the perpendicular component of the neutrino momentum, $-\vec P_\perp$, unchanged. The magnitude of the neutrino momentum in this frame is fixed by the masses, so that
\begin{equation}
\vec P_\nu^{\,*}=-\vec P_\perp\pm\sqrt{p^{*2}-P_\perp^2}\;\vec e_\parallel,\qquad
p^*=\frac{m_{\Lambda_b}^2-m_{X_c\mu}^2}{2m_{\Lambda_b}}.
\label{eq:P*}
\end{equation}
With $\hat k$ close to the flight direction and $\hat r$ and $\hat n$ nearly perpendicular to it, $\cos\alpha_k$ depends on $\vec P_\perp$ only through its magnitude, whereas $\cos\alpha_i\simeq-\vec P_\perp\cdot\hat\imath/p^*$ for $i=r,n$.

An error $\vec\delta$ on the SV position, the PV uncertainty being negligible, tilts the measured flight direction, to first order in $\delta/L$, by
\begin{equation}
\vec\varepsilon=\frac{\vec\delta-(\vec\delta\cdot\vec e_\parallel)\,\vec e_\parallel}{L},\qquad L=|\vec V_{\rm SV-PV}|.
\end{equation}
The perpendicular visible momentum, measured relative to the tilted direction, shifts by $\delta\vec P_\perp\simeq-P_\parallel\,\vec\varepsilon$. Since $P_\parallel$ is large (median 60~GeV in our sample), a tilt of $|\vec\varepsilon|=10^{-2}$ shifts it by 0.6~GeV. This shift is comparable to the median $P_\perp\approx0.9$~GeV and to $p^*$, which is of order 1~GeV.

For the transverse axes, this gives $|\delta\cos\alpha_i|\simeq(P_\parallel/p^*)\,|\vec\varepsilon\cdot\hat\imath|$. Let $\theta$ be the  polar angle of the flight direction in the laboratory frame. We decompose the SV error into its longitudinal component $\delta_z$, its radial component $\delta_\rho$ along the transverse projection of $\vec e_\parallel$ and its azimuthal component $\delta_\phi$ along $\hat n$. Then
\begin{equation}
\vec\varepsilon\cdot\hat n=\frac{\delta_\phi}{L},\qquad
\vec\varepsilon\cdot\hat r\simeq\frac{\delta_z\sin\theta-\delta_\rho\cos\theta}{L}.
\end{equation}
A longitudinal error therefore leaves $\cos\alpha_n$ unchanged, provided that the tilted $P_\perp$ does not exceed $p^*$, so that Eq.~\eqref{eq:P*} still has a solution. The $\hat n$ axis thus depends essentially only on the transverse resolution. The $\hat r$ axis is affected by both resolutions, with weights that are comparable on average for jets spread over $|\eta|<2.4$. Figure~\ref{fig:TF_pol_smear} shows this pattern. At equal widths, $\hat r$ responds similarly to the two resolutions and less than $\hat n$ to the transverse one. Its stronger dependence along the longitudinal axis of the grid reflects the larger longitudinal widths.

Because $P_\parallel$ and $L$ both scale with the $\Lambda_b$ momentum, the size of this effect is largely independent of it. With $L=(p_{\Lambda_b}/m_{\Lambda_b})\,ct$, where $ct$ is the proper decay length ($c\tau\approx0.44$~mm), one finds $(P_\parallel/p^*)|\vec\varepsilon|\approx(m_{\Lambda_b}/p^*)\,\delta_\perp/(ct)$ up to a factor of order one. Here $\delta_\perp$ is the component of the SV error perpendicular to the flight direction. Resolutions of 60--100~$\mu$m therefore smear $\cos\alpha_r$ and $\cos\alpha_n$ by a sizable fraction of their range. Other measured quantities, such as the MET, constrain the orientation of the neutrino momentum about the flight direction far more weakly, so that this limitation also applies to the networks.

The magnitude $|\vec P_\perp|$ changes through the component of $\vec\varepsilon$ along $\vec P_\perp$. Since $\vec P_\perp$ takes all orientations about the flight direction, both resolutions contribute, and $\cos\alpha_k$ degrades with both in the analytical reconstruction. The $\hat k$ angle, however, can also be inferred from quantities that do not depend on the vertex positions. In the CM frame of the two $b$ jets, the neutrino energy satisfies $E_\nu\simeq\gamma p^*(1+\beta\cos\alpha_k)$, where $\gamma$ and $\beta$ are the Lorentz factor and velocity of the $\Lambda_b$ in that frame. They can be estimated from the energy of the partner $b$ jet, which recoils against the $b$ quark that forms the $\Lambda_b$. We find that, for this angle, the transformer relies mainly on the polar angle of the muon and on the momentum and energy of the partner $b$ jet, which are largely insensitive to the vertex smearing. This explains why the $\hat k$ axis depends only weakly on the vertex resolution in Fig.~\ref{fig:TF_pol_smear}.

\section{Architectures and training of the networks}
\label{app:networks}
This appendix gives the architectures, the activation functions, the loss functions and the training parameters of the DNNs of Sec.~\ref{sub:dnn} and of the transformer of Sec.~\ref{subsec:transformer_impl}.

\subsection{Deep neural networks}
\label{app:dnn-details}
The polarization network is a fully connected DNN with four hidden layers, each with layer normalization~\cite{ba2016layernormalization} and Leaky ReLU activation~\cite{maas2013rectifier}, dropout after the first three, and a linear output layer with one node per angle. The layer sizes, the dropout rates and the initialization are given in Table~\ref{tab:hyperparams}. The loss function is the mean squared error of the three angles,
\begin{equation}
L_{\rm MSE}=\frac1N\sum_{j=1}^{N}\sum_{i=k,r,n}\left(\hat\alpha_{i,j}-\alpha_{i,j}\right)^2,
\label{eq:L_MSE}
\end{equation}
where $N$ is the number of events in a batch, $j$ the event index, and $\hat\alpha_{i,j}$ and $\alpha_{i,j}$ the predicted and the true angles.

The spin-correlation network of Sec.~\ref{sub:spin-network} consists of one encoder and two output heads. The encoder has the architecture of the polarization network with its output layer replaced by a further hidden layer of 64 nodes. It is applied in turn to each of the two jets, with the features of that jet and the $\MET$ as input. A polarization head, a linear layer $64\to3$ that is also shared by the two jets, predicts the angles $\alpha_i^1$ and $\alpha_i^2$ from the respective encoding. A spin-correlation head receives the concatenation of the two 64-dimensional encodings and has the layer sizes $128\to64\to9$, with a Leaky ReLU activation in the hidden layer. Its hyperbolic tangent at the output matches the range $[-1,1]$ of the nine spin-correlation labels of Table~\ref{tab:model}. The network is trained with the loss of Eq.~\eqref{eq:L_MSE}, summed with equal weights over the nine labels and the six angles. For both DNNs, the weights of the epoch with the lowest validation loss are retained.

\begin{table}[tbp]
\footnotesize
\caption{Hyperparameters of the DNNs.}
\label{tab:hyperparams}
\begin{ruledtabular}
\begin{tabular}{ll}
Hyperparameter & Value\\
\hline
\multicolumn{2}{c}{Polarization network}\\
\hline
Architecture & Features $\to1024\to512$\\
& $\to256\to128\to3$\\
Activation & Leaky ReLU(0.01)~\cite{maas2013rectifier}\\
Normalization & Layer normalization~\cite{ba2016layernormalization}\\
Dropout (layers 1, 2, 3) & 30\%, 20\%, 10\%\\
Batch size & 32768\\
\hline
\multicolumn{2}{c}{Spin-correlation network}\\
\hline
Encoder (shared by the two jets) & Features $\to1024\to512$\\
& $\to256\to128\to64$\\
Encoder activation & Leaky ReLU(0.01)~\cite{maas2013rectifier}\\
Encoder normalization & Layer normalization~\cite{ba2016layernormalization}\\
Encoder dropout (layers 1--4) & 50\%, 30\%, 20\%, 10\%\\
Polarization head (shared) & Encoding $64\to3$\\
Spin-correlation head & Encodings $128\to64\to9$\\
& (tanh at the output)\\
Batch size & 16384\\
\hline
\multicolumn{2}{c}{Both networks}\\
\hline
Initialization & He~\cite{DBLP:journals/corr/HeZR015}\\
Optimizer & AdamW~\cite{loshchilov2019decoupledweightdecayregularization}\\
& (weight decay 0.01)\\
Learning rate & $10^{-3}$\\
LR scheduler & ReduceLROnPlateau\\
& (patience\,=\,80, factor\,=\,0.9)\\
Max epochs & 2000\\
Early stopping & patience\,=\,150 (validation loss,\\
& relative improvement $10^{-3}$)\\
\end{tabular}
\end{ruledtabular}
\end{table}

\subsection{Transformer}
\label{app:tf-details}
The hyperparameters are listed in Table~\ref{tab:transformer_hyperparams}. The 16 features of each constituent are embedded into $d=64$ dimensions by a linear layer followed by layer normalization and a SiLU activation~\cite{elfwing2018sigmoid}, and a fixed sinusoidal positional encoding~\cite{vaswani2017attention} of the energy ordering is added. The network performs slightly better with this ordering than with a random one.

In each encoder layer, the embedding vectors of the constituents of a jet form the rows of a matrix $X$, one row per constituent. Multiplying $X$ by learned weight matrices gives the queries $Q=XW_Q$, the keys $K=XW_K$ and the values $V=XW_V$, again with one row per constituent, and the self-attention is
\begin{equation}
{\rm Attention}(Q,K,V)={\rm softmax}\!\left(\frac{QK^{\rm T}}{\sqrt{d_k}}\right)V,
\label{eq:attention}
\end{equation}
where $d_k$ is the number of columns of $Q$ and $K$ and the softmax acts on each row. The element $(i,j)$ of $QK^{\rm T}$ compares the query of constituent $i$ with the key of constituent $j$. After the softmax, it is the weight with which the value of constituent $j$ enters the new embedding of constituent $i$, so that each constituent receives a weighted sum of the values of all constituents. Each encoder layer combines this attention, performed in parallel by several heads with independent weights, with a feed-forward network applied to each constituent, with residual connections and layer normalization~\cite{ba2016layernormalization}. The network has two encoder layers with eight heads of dimension $d_k=8$ and a feed-forward network of width 256 with GELU activation~\cite{hendrycks2023gaussianerrorlinearunits}. In each layer, the layer normalization precedes each sublayer, and dropout with a rate of 10\% is applied. The embeddings are then averaged over the constituents, excluding the padded positions, into a 64-dimensional jet vector, which is concatenated with the 33 event-level features.
The resulting 97-dimensional vector is projected to 256 dimensions by a linear layer with layer normalization and SiLU activation. It is then passed through three residual blocks~\cite{he2016deepresiduallearning} of widths 256, 128 and 64, with dropout rates of 30\%, 20\% and 0, connected by linear layers that reduce the width. Each block consists of two linear layers with layer normalization and SiLU activations and a skip connection that adds the input of the block to its output. The output head, $64\to128\to3$, ends with a sigmoid scaled to the range $[0,\pi]$ of the angles. The network has about $3.5\times10^5$ trainable parameters.

As for the polarization DNN, the loss function is the mean squared error of Eq.~\eqref{eq:L_MSE}. The learning rate is halved whenever the validation loss has not improved for 5 epochs, down to $10^{-6}$. The training is stopped when the validation loss has not improved for 20 epochs, which typically happens after about 200 epochs, and the network of the best epoch is kept.

\begin{table}[tbp]
\footnotesize
\caption{Hyperparameters of the transformer.}
\label{tab:transformer_hyperparams}
\begin{ruledtabular}
\begin{tabular}{ll}
Hyperparameter & Value\\
\hline
\multicolumn{2}{c}{Architecture}\\
\hline
Constituents & Ten most energetic\\
Embedding & $16\to64$, sinusoidal positions\\
Encoder layers & 2 (8 heads each)\\
Feed-forward width & 256\\
Encoder activation & GELU~\cite{hendrycks2023gaussianerrorlinearunits}\\
Encoder dropout & 10\%\\
Pooling & Masked mean\\
Fusion & $(64+33)\to256$\\
Residual blocks & $256\to128\to64$\\
Block dropout & 30\%, 20\%, 0\\
Output head & $64\to128\to3$, $\pi\times$sigmoid\\
Activation & SiLU~\cite{elfwing2018sigmoid}\\
Normalization & Layer normalization~\cite{ba2016layernormalization}\\
\hline
\multicolumn{2}{c}{Training}\\
\hline
Loss & MSE, Eq.~\eqref{eq:L_MSE}\\
Batch size & 8192\\
Optimizer & Adam~\cite{kingma2017adammethodstochasticoptimization}\\
& (weight decay $10^{-5}$)\\
Learning rate & $10^{-3}$\\
LR scheduler & ReduceLROnPlateau\\
& (patience\,=\,5, factor\,=\,0.5)\\
Early stopping & patience\,=\,20 (validation loss)\\
\end{tabular}
\end{ruledtabular}
\end{table}

\bibliography{references}
\end{document}